\documentclass[%
reprint,
superscriptaddress,
nofootinbib,
amsmath,
amssymb,
aps,
floatfix,
showkeys,
]{revtex4-2}

\usepackage[colorlinks,citecolor=blue,linkcolor=blue,anchorcolor=blue,filecolor=blue,
urlcolor=blue]{hyperref}

\usepackage{graphicx,color,xcolor}
\usepackage{amsfonts,amsmath}
\usepackage{amssymb,ulem}
\usepackage{dcolumn}
\usepackage{bm,lipsum}
\usepackage[utf8]{inputenc}
\usepackage{subeqnarray}
\usepackage{array}
\usepackage{epsfig,hyperref}
\usepackage{morefloats}
\usepackage{relsize}
\usepackage{url}
\usepackage{orcidlink}
\usepackage{lineno}
\usepackage[none]{hyphenat}

\usepackage{comment}

\begin{document}

\preprint{ }

\title{Walecka meets Bethe–Weizsäcker: From infinity to nuclei and beyond}

\author{Luiz L. Lopes~\orcidlink{0000-0003-0982-9774}}

\affiliation{ Universidade Federal de Ciência e Inovação de Minas Gerais; CEP 37.022-560, Varginha - MG - Brazil\\}

\begin{abstract}
Starting from Walecka-type models of quantum hadrodynamics
(QHD) within the mean-field approximation for infinite
homogeneous nuclear matter, I estimate all five
coefficients of the Bethe--Weizs\"acker mass formula
without introducing additional free parameters.
Remarkably, not a single differential equation needs
to be solved numerically throughout the entire nuclear
matter calculation, which reduces to algebraic equations
and numerical quadratures. The only additional ansatz
regarding the spatial structure of nuclear matter is
the density profile $n(z)$. Both the Heaviside and
Woods--Saxon distributions are considered, with the
diffuseness of the latter determined variationally.
The introduction of a diffuse surface reduces the
surface coefficient from 46--54 MeV to 19--21 MeV.
For four QHD parametrizations, the predicted binding
energies per nucleon of eleven benchmark nuclei exhibit
mean absolute percentage deviations below 2\% relative
to the AME2020 data, after readjusting the scalar meson
mass without altering any homogeneous matter properties.
For the L3$\omega\rho$ parametrization, the analysis
is extended to 250 nuclei, yielding mean deviations
of only 0.62\% and 0.59\% for the constant and
mass-dependent asymmetry coefficients, respectively.
I further construct a unified neutron star equation
of state (EOS) in which the same QHD parametrization
describes nuclear clusters, the free neutron gas,
and homogeneous matter in $\beta$ equilibrium.
Comparison with CUTER v2 reveals remarkable agreement
throughout the outer crust and relative differences
of $\lesssim 0.5\%$ in all analyzed macroscopic
neutron star properties, despite the considerable
simplicity of the proposed formalism.
\end{abstract}

\maketitle

\section{Introduction}

The study of nuclear physics spans more than a century, dating back to the pioneering work of Rutherford in 1911, which established the existence of the atomic nucleus. In the early attempts to understand nuclear structure, electrons were assumed to be present inside the nucleus, both to account for nuclear stability and to reconcile the observed relationship between nuclear masses and electric charges. For instance, the alpha particle, whose mass is approximately four times that of the proton but whose electric charge is only twice the elementary charge, was believed to be composed of four protons and two electrons~\cite{Lilley2001}. This picture changed dramatically with the discovery of the neutron by Chadwick in 1932, establishing the basis of our modern understanding of the atomic nucleus as a system composed of protons and neutrons interacting through nuclear forces.

Among the earliest successful models developed within this new picture of nuclear structure is the semi-empirical mass formula, proposed by von Weizsäcker in 1935 and subsequently refined by Bethe and Bacher in 1936, commonly referred to as the Bethe–Weizsäcker mass formula~\cite{Bethe1936}.  Inspired by the liquid-drop model, it describes the nuclear binding energy in terms of five contributions: a volume term associated with the saturation of nuclear forces, a surface term accounting for the reduced binding of nucleons near the nuclear surface, a Coulomb term arising from the electrostatic repulsion between protons, an asymmetry term penalizing an imbalance between neutron and proton numbers, and a pairing term accounting for the additional stability of even–even nuclei. Remarkably, despite its simplicity and the development of much more sophisticated nuclear models over the following decades, the formula continues to be used and refined to this day to achieve increasingly accurate predictions of nuclear masses~\cite{Royer2006,Basu2006,Gjorgievska2024}.

Still in the 1930s, Yukawa proposed that the nuclear force could be understood in terms of the exchange of massive mesons between nucleons, providing a microscopic picture of the nuclear interaction and naturally accounting for its finite range~\cite{Yukawa1935}. One of the most remarkable successes of Yukawa's theory was the prediction of the existence of the pion, which was experimentally discovered more than a decade later, in 1947, by César Lattes and collaborators~\cite{Lattes1947}.

Over the following decades, several models were developed to describe different aspects of nuclear structure, including the nuclear shell model, which successfully explained the existence of magic numbers~\cite{Lilley2001}, the collective model, which accounted for nuclear deformation and rotational and vibrational excitations, and the Woods–Saxon potential, which provided a more realistic description of the nuclear mean field~\cite{Woods1954}.  In 1955, Johnson and Teller proposed a classical
field theory to address the nuclear many-body
problem, in which the nuclear interaction is
described by a neutral scalar meson
field~\cite{JohnsonTeller1955}. One year later,
Duerr developed a relativistically invariant
version of this theory, incorporating both scalar
and vector contributions to the nuclear
interaction~\cite{Duerr1956}. A major step forward
was taken in 1974, when Walecka formulated the
nuclear many-body problem within a relativistic
quantum field theory in which the nuclear
interaction is mediated by the exchange of two
massive mesons, an attractive scalar meson and a
repulsive vector meson, coupled to the nucleons
through Yukawa-type interactions~\cite{WALECKA1974}.
This approach laid the foundations of what would
later become known as Quantum Hadrodynamics
(QHD)~\cite{Serot_1992}.

Since then, QHD and its extensions -- such as the inclusion of
nonlinear terms and additional mesonic fields~\cite{Boguta,GLENDENNING1982,IUFSU,dex19jpg} -- have been successfully employed to
describe the properties of finite nuclei, both within the
semiclassical Thomas--Fermi approximation~\cite{BogutaTF,SerotTF}
and through the self-consistent solution of the Dirac equation
coupled to the meson field equations~\cite{Ring1996,Lala1997}. However, it is in the description of infinite nuclear matter within
the mean-field approximation that QHD truly excels. It has been
extensively employed in the literature to model the core of neutron
stars, successfully satisfying both nuclear physics constraints
derived from terrestrial experiments~\cite{Dutra2014,Micaela2017,Essick2021} and astrophysical constraints
inferred from astronomical observations and gravitational-wave
measurements~\cite{Salmi_2024,AbbottPRL,Miller_2026,Lopes2022CTP}.
One of the reasons for the success of QHD in describing infinite
nuclear matter within the mean-field approximation is its relative
simplicity. The quantum meson fields are replaced by their classical
expectation values, and the coupled differential field equations
reduce to a set of algebraic equations. This greatly simplifies
not only the numerical calculations but also the physical
interpretation of the analytical expressions~\cite{Glenbook,LopesUNIVERSE2025}.

The aim of the present work is to extend the simplicity and low
computational cost of the mean-field description of infinite
nuclear matter to the study of finite nuclei. To accomplish this,
I estimate the coefficients of the Bethe--Weizs\"acker mass
formula directly from QHD, without introducing additional free parameters
into the underlying QHD model.

Naturally, some modifications to the homogeneous matter
description of QHD are required to account for nuclear surface
effects. To estimate the surface energy coefficient, I consider
the excess energy arising from the presence of an interface
between nuclear matter and the vacuum, relative to the energy
that the same number of nucleons would have in infinite nuclear
matter at the saturation. Physically, this excess energy arises from
the absence of interacting nucleons on the outer side of the
nuclear surface~\cite{Nemeth1968,Centelles1998,DelEstal1999}.
To perform these calculations, a functional form for the
density profile, $n(z)$, must be assumed. I first develop the
formalism in a general way and subsequently consider two
different density profiles: a Heaviside step function,
corresponding to a nucleus with a constant interior density
and a sharp surface, and a smooth Woods--Saxon distribution~\cite{Woods1954},
whose diffuseness parameter $d$ is determined variationally
by minimizing the surface energy. 
Therefore, although the
latter introduces an additional degree of freedom, $d$ does
not constitute a new free parameter of the model.

A particularly important advantage of the present
approach is that, unlike conventional self-consistent
relativistic Thomas--Fermi calculations and mean-field
calculations based on the Dirac equation, the
description of finite nuclei does not require the
numerical solution of any differential equations.
Instead, the meson fields are determined entirely
from the algebraic equations of homogeneous nuclear
matter, while finite-size effects are incorporated
through analytical expressions and numerical
quadratures.
Although the calculations are conceptually
straightforward, some of the analytical derivations
are rather involved. Moreover, to the best of my
knowledge, the specific procedure developed here to
determine the Bethe--Weizs\"acker coefficients from QHD
is original. For these reasons, I present the
derivations in as much detail as possible.

Once the coefficients of the Bethe--Weizs\"acker mass formula
have been determined, I calculate the binding energy per
nucleon ($B/A$) for several nuclei and compare the results
with modern experimental data provided by the 2020 Atomic
Mass Evaluation (AME2020)~\cite{AME2020}. Finally, I extend this formalism
to calculate the crust of neutron stars using the coefficients
directly determined from QHD, thus providing a unified
description of the crust and core. I compare the results
with those obtained using the CUTER v2 code~\cite{Davis2024,Davis2025}
and investigate how the different crust descriptions affect the macroscopic
properties of neutron stars.

\section{QHD in the mean-field approximation}

The QHD Lagrangian density employed in this work, already
within the mean-field approximation (MFA), is given by~\cite{Serot_1992,Glenbook,LopesUNIVERSE2025}:

\begin{align}
\mathcal{L}_{\rm QHD} ={}&
\sum_{b=p,n}\bar{\psi}_b
\bigg[
i\gamma^\mu\partial_\mu
-\left(M_b-g_\sigma\sigma_0\right)
\nonumber\\
&-g_\omega\gamma^0\omega_0
-\frac{g_\rho}{2}\gamma^0\tau_{3b}\rho_0
\bigg]\psi_b
\nonumber\\
&-\frac{1}{2}m_\sigma^2\sigma_0^2
+\frac{1}{2}m_\omega^2\omega_0^2
+\frac{1}{2}m_\rho^2\rho_0^2
\nonumber\\
&-U_\sigma(\sigma_0)
+U_{\omega\rho}(\omega_0,\rho_0).
\label{eq:QHD_Lagrangian}
\end{align}
where $\psi_b$ is the Dirac field of the nucleon species
$b$ ($b=p,n$), $M_b$ is its bare mass, and $\gamma^\mu$
are the Dirac matrices. The $\sigma_0$, $\omega_0$, and
$\rho_0$ are the mean-field values of the isoscalar-scalar,
isoscalar-vector, and isovector-vector meson fields,
respectively. The $g_i$ and $m_i$ ($i=\sigma,\omega,\rho$)
are the corresponding Yukawa coupling constants and meson
masses, while $\tau_{3b}$ is the eigenvalue of the third
component of the isospin Pauli matrices, being $+1$ for
protons and $-1$ for neutrons. 
The nonlinear contributions to the Lagrangian density
are explicitly given by~\cite{Boguta,IUFSU,lopes2024PRCb}:

\begin{equation}
U_\sigma(\sigma_0) =
\frac{\kappa M_N}{3}(g_\sigma\sigma_0)^3
+\frac{\lambda}{4}(g_\sigma\sigma_0)^4,
\label{eq:Usigma}
\end{equation}

\begin{equation}
U_{\omega\rho}(\omega_0,\rho_0) =
\frac{\xi}{4}(g_\omega\omega_0)^4
+\Lambda_{\omega\rho}
(g_\omega\omega_0)^2(g_\rho\rho_0)^2.
\label{eq:Uomegarho}
\end{equation}

The parameters $\kappa$ and $\lambda$ govern the nonlinear
scalar meson self-interactions, $\xi$ controls the vector
meson self-interaction, and $\Lambda_{\omega\rho}$ accounts
for the nonlinear coupling between the isoscalar-vector
and isovector-vector meson fields, allowing for a better
description of the symmetry energy slope~\cite{Rafa2011}.

Applying the Euler--Lagrange equations to the nucleon fields yields the
single-particle energy eigenvalue, which is equal to the chemical potential
at $T=0$ K evaluated at the corresponding Fermi momentum:

\begin{equation}
    E_i(k_{F,i}) = \mu_i
    = \sqrt{k_{F,i}^{\,2} + M^{*2}_i}
    + g_\omega \omega_0
    + \frac{g_\rho}{2}\tau_{3i}\rho_{0},
    \label{eq:nucleon_chemical_potential}
\end{equation}
where $M_i^*=M_i-g_\sigma\sigma_0$ is the effective nucleon mass,
$k_{F,i}$ is the Fermi momentum of species $i$.

In the same sense, applying the Euler--Lagrange equations to the mesonic fields yields
their expectation values in the mean-field approximation:

\begin{align}
    m_\sigma^2 \sigma_0
    + \frac{\partial U_\sigma}{\partial \sigma_0}
    &= g_\sigma n_s, \nonumber
    \\
    m_\omega^2 \omega_0
    + \frac{\partial U_{\omega\rho}}{\partial \omega_0}
    &= g_\omega n, \nonumber
    \\
    m_\rho^2 \rho_{0}
    + \frac{\partial U_{\omega\rho}}{\partial \rho_{0}}
    &= \frac{g_\rho}{2}(n_p-n_n),
    \label{eq:fields_mfa}
\end{align}
where $n=n_p+n_n$ is the total baryon density and
$n_s$ is the total scalar density. At zero temperature,
these quantities are explicitly given by:

\begin{equation}
n = \sum_{i=p,n}\frac{1}{\pi^2}
\int_0^{k_{F,i}} k^2\,dk
= \sum_{i=p,n}\frac{k_{F,i}^3}{3\pi^2},
\label{eq:baryon_density}
\end{equation}

\begin{equation}
n_s = \sum_{i=p,n}\frac{1}{\pi^2}
\int_0^{k_{F,i}}
\frac{M_i^* k^2}{\sqrt{k^2+M_i^{*2}}}\,dk.
\label{eq:scalar_density}
\end{equation}

Since infinite homogeneous nuclear matter is considered,
all mesonic mean fields are spatially constant.

The nucleonic contribution to the energy density is obtained from
the Fermi--Dirac distribution, which at zero temperature reduces to
the Heaviside function,
$f_i(k)=\Theta(k_{F,i}-k)$, restricting the momentum integrals to the
corresponding Fermi momenta~\cite{Huang2001}. For static mesonic mean fields, the
mesonic contribution follows from the Hamiltonian density,
$\langle\mathcal{H}_{\mathrm{}}\rangle
=-\langle\mathcal{L}_{\mathrm{}}\rangle$.
Using the meson field equations, the total energy density can be
written as:

\begin{equation}
\begin{aligned}
    \varepsilon ={}&
    \sum_{i=p,n}\frac{1}{\pi^2}
    \int_0^{k_{F,i}}
    k^2\sqrt{k^2+M^{*2}}\,dk
    + \frac{1}{2}m_\sigma^2\sigma_0^2
    + U_\sigma(\sigma_0)
    \\
    &+ \frac{1}{2}m_\omega^2\omega_0^2
    + \frac{1}{2}m_\rho^2\rho_0^2
    + 3U_{\omega\rho}(\omega_0,\rho_0).
    \label{eq:energy_density}
\end{aligned}
\end{equation}

The pressure follows from the zero-temperature thermodynamic relation:

\begin{equation}
    p = \sum_{i=p,n}\mu_i n_i-\varepsilon.
    \label{eq:pressure_thermodynamic}
\end{equation}

Another important quantity is the density-dependent
nuclear symmetry energy, $S(n)$. Within the parabolic
approximation, it can be determined from the second
derivative of the energy per nucleon with respect to
the isospin asymmetry~\cite{Glenbook}:

\begin{equation}
S(n)=\frac{1}{2}
\left.
\frac{\partial^2(\varepsilon/n)}{\partial\delta^2}
\right|_{\delta=0},
\label{eq:symmetry_energy}
\end{equation}
where $\delta=(n_n-n_p)/n$ is the isospin asymmetry
parameter. 
For the QHD Lagrangian considered in this work, the
density-dependent symmetry energy can be explicitly
written as:

\begin{equation}
S(n)=
\frac{k_F^2}{6\sqrt{k_F^2+M^{*2}}}
+\frac{g_\rho^2}{8m_\rho^{*2}}n,
\label{eq:symmetry_energy_explicit}
\end{equation}
where $k_F=(3\pi^2n/2)^{1/3}$ is the Fermi momentum
of symmetric nuclear matter, and $m_\rho^*$ is the
effective mass of the $\rho$ meson, given by:

\begin{equation}
m_\rho^{*2}=m_\rho^2+
\left.
\frac{\partial^2 U_{\omega\rho}}{\partial\rho_0^2}
\right. 
\label{eq:rho_effective_mass} .
\end{equation}

I also define:

\begin{equation}
S_0=S(n_0),
\label{eq:symmetry_energy_saturation}
\end{equation}
which is the nuclear symmetry energy at the saturation point

\section{The Bethe--Weizs\"acker mass formula}

Within the Bethe--Weizs\"acker mass formula~\cite{Bethe1936}, the binding
energy of a nucleus composed of $Z$ protons and $N$
neutrons, with mass number $A=N+Z$, is expressed in
terms of five contributions:

\begin{align}
B(Z,N) ={}& -a_V A + a_S A^{2/3}
+a_C\frac{Z(Z-1)}{A^{1/3}}
\nonumber\\
&+a_a\frac{(N-Z)^2}{A}
-\delta(Z,N).
\label{eq:BW}
\end{align}
where $a_V$, $a_S$, $a_C$, and $a_a$ are the volume,
surface, Coulomb, and asymmetry energy coefficients,
respectively. The volume term is directly related to
the saturation of nuclear forces, which implies that
each nucleon interacts predominantly with its nearest
neighbors, making the binding energy approximately
proportional to the total number of nucleons. The
surface term accounts for the reduced binding of
nucleons near the nuclear surface due to the absence
of interacting nucleons on its outer side. The Coulomb
term accounts for the electrostatic repulsion between
protons, while the asymmetry term penalizes an imbalance
between neutron and proton numbers, reflecting the
isospin dependence of the nuclear interaction and the
Pauli exclusion principle. Finally, $\delta(Z,N)$ accounts
for nuclear pairing effects, which favor the formation
of even--even nuclei over odd--odd ones~\cite{Lilley2001}.

Traditionally, the coefficients of the Bethe--Weizs\"acker
mass formula are treated as free parameters, determined
phenomenologically through least-squares fits to
experimental nuclear masses
or binding energies~\cite{Royer2006,Basu2006,Gjorgievska2024}.
Consequently, different datasets and minimization criteria
may lead to slightly different sets of coefficients.
In contrast, in the present work, I estimate these
coefficients directly from the underlying QHD parameters,
rather than treating them as independent free parameters.

From the Bethe--Weizs\"acker mass formula, two other
important quantities can be directly obtained: the
nuclear mass $M$ and the binding energy per nucleon
$B/A$:

\begin{equation}
M(Z,N) = ZM_p + NM_n + B(Z,N),
\label{eq:nuclear_mass}
\end{equation}

\begin{align}
\frac{B}{A} ={}& -a_V + \frac{a_S}{A^{1/3}}
+a_C\frac{Z(Z-1)}{A^{4/3}}
\nonumber\\
&+a_a\left(\frac{N-Z}{A}\right)^2
-\frac{\delta(Z,N)}{A}.
\label{eq:binding_per_nucleon}
\end{align}

\section{Walecka meets Bethe--Weizs\"acker: From infinity to nuclei}

\subsection{The volume coefficient}

The volume coefficient is the simplest one to obtain,
since QHD in the MFA, as presented in Sec.~II, already
describes infinite homogeneous nuclear matter, in which
the Coulomb interaction is absent. Therefore, one only
needs to take the infinite matter limit of the
Bethe--Weizs\"acker mass formula for symmetric nuclear
matter ($N=Z$), consistently neglecting the Coulomb
contribution. In this limit, both the surface and pairing
contributions per nucleon vanish, yielding:

\begin{equation}
\lim_{A\to\infty}\frac{B}{A}= - a_V.
\label{eq:volume_limit}
\end{equation}

Hence, the volume coefficient is directly identified
with the binding energy per nucleon of symmetric nuclear
matter at saturation, as predicted by QHD:

\begin{equation}
a_V=\left|\frac{\varepsilon(n_0)}{n_0}-M_N\right|,
\label{eq:volume_coefficient}
\end{equation}
where $n_0$ is the saturation density, determined by the
condition $p(n_0)=0$  corresponding to
the minimum of the energy per nucleon.

\subsection{The surface coefficient}

To describe finite nuclei, one naturally needs to impose
a spatial limitation on the nuclear matter distribution,
thus introducing an interface between nuclear matter
and the surrounding vacuum. The presence of such an interface breaks the spatial
translational invariance of infinite nuclear matter.
Consequently, nucleons near the surface experience a
different interaction environment from that of nucleons deep inside
the nucleus, owing to the absence of interacting nucleons
on the vacuum side of the interface. The resulting
reduction in nuclear binding gives rise to an excess
energy relative to infinite nuclear matter at saturation,
which is identified as the nuclear surface energy.

Within the semi-infinite nuclear matter approximation~\cite{Nemeth1968,Centelles1998,DelEstal1999},
the surface tension, $\tau$, is defined as the excess
energy per unit area relative to that of infinite
homogeneous nuclear matter at saturation containing
the same number of nucleons:

\begin{equation}
\tau = \int_{-\infty}^{+\infty}
\left[\mathcal{E}(z) -
\frac{\varepsilon(n_0)}{n_0}n(z)\right] dz,
\label{eq:surface_tension}
\end{equation}
where $\mathcal{E}(z)$ is the energy density, which
may now depend on the spatial coordinate $z$, $n(z)$
is the spatially dependent baryon density, and
$\varepsilon(n_0)/n_0$ is the energy per nucleon of
infinite symmetric nuclear matter at saturation.

Since $\tau$ represents the excess energy per unit area,
the total surface energy of a spherical nucleus of
radius $R$ is given by:

\begin{equation}
E_S = 4\pi R^2\tau.
\label{eq:surface_energy}
\end{equation}

Assuming a spherical nucleus with an equivalent uniform
density equal to the saturation density $n_0$, the total
number of nucleons is given by:

\begin{equation}
A = \frac{4\pi}{3}R^3 n_0.
\end{equation}

Solving for $R$, one obtains the well-known relation~\cite{Lilley2001}:

\begin{equation}
R=r_0 A^{1/3},
\end{equation}
where:

\begin{equation}
r_0=\left(\frac{3}{4\pi n_0}\right)^{1/3}.
\label{eq:r0}
\end{equation}

The surface energy can be rewritten as:

\begin{equation}
E_S = 4\pi r_0^2\tau A^{2/3}.
\end{equation}

By identifying this expression with the surface term
of the Bethe--Weizs\"acker mass formula, $a_S A^{2/3}$,
one directly obtains:

\begin{equation}
a_S = 4\pi r_0^2\tau.
\label{eq:surface_coefficient}
\end{equation}

To determine $\tau$, however, an ad hoc functional form
for the density profile $n(z)$ must be assumed. The choice
of this density profile constitutes the only additional
input external to the QHD framework employed in the
present work. Regardless of the particular choice of the density
profile, it must satisfy the following boundary
conditions:

\begin{equation}
\lim_{z\to-\infty}n(z)=n_0,
\qquad
\lim_{z\to+\infty}n(z)=0,
\label{eq:boundary_conditions}
\end{equation}
ensuring that the density approaches the saturation
density deep inside the nuclear matter and vanishes
far into the surrounding vacuum. 

\subsection*{First Approach: Heaviside}

The simplest and most natural choice is a Heaviside
step function, for which the nuclear density is uniform
throughout the interior of the nucleus and drops
abruptly to zero at the nuclear surface:

\begin{equation}
n(z)=n_0\Theta(-z),
\label{eq:heaviside_profile}
\end{equation}
where the interface between nuclear matter and the
vacuum is located at $z=0$.

For a general two-body interaction $V(\mathbf{r}-\mathbf{r}')$,
the corresponding interaction energy is given by~\cite{Nemeth1968}:

\begin{equation}
E_{\rm int} = \frac{1}{2}
\int d^3r \int d^3r'\,
n(\mathbf{r})n(\mathbf{r}')
V(\mathbf{r}-\mathbf{r}'),
\label{eq:interaction_energy}
\end{equation}
where the factor $1/2$ is introduced to avoid double
counting the interactions between pairs of nucleons.
The excess energy associated with the presence of the
nuclear surface is then obtained by subtracting the
interaction energy that would be present if nuclear
matter also occupied the region $z'>0$. Therefore,
for the Heaviside density profile, the excess energy
per unit area reads:

\begin{equation}
\tau = -\frac{n_0^2}{2}
\int_{-\infty}^{0} dz
\int_{0}^{+\infty} dz'
\int d^2s\,
V\left(\sqrt{s^2+(z-z')^2}\right),
\label{eq:surface_general_potential}
\end{equation}
where $\mathbf{s}$ is the relative displacement between
two nucleons in the plane parallel to the nuclear
surface, and $s=|\mathbf{s}|$.

Within QHD, the nuclear interaction is mediated by
the exchange of massive mesons through Yukawa-type
interactions. For symmetric nuclear matter, only the
isoscalar mesons $\sigma$ and $\omega$ contribute at
the mean-field level. Using the bare Yukawa potentials,
the resulting two-body interaction is given by~\cite{WALECKA1974,Serot_1992}:

\begin{equation}
V(r) =
-\frac{g_\sigma^2}{4\pi}\frac{e^{-m_\sigma r}}{r}
+\frac{g_\omega^2}{4\pi}\frac{e^{-m_\omega r}}{r},
\label{eq:Yukawa_potential}
\end{equation}
where $r=|\mathbf{r}-\mathbf{r}'|$. The first term
represents the attractive scalar interaction, while
the second represents the repulsive vector interaction.

Substituting the Yukawa potentials into
Eq.~\eqref{eq:surface_general_potential}, and taking into
account that the scalar meson couples to the scalar
density, while the vector meson couples to the baryon
density, one obtains:

\begin{align}
\tau_H ={}&
\frac{g_\sigma^2 n_{s,0}^2}{8\pi}
\int_{-\infty}^{0} dz
\int_{0}^{+\infty} dz'
\int d^2s\,
\frac{e^{-m_\sigma r}}{r}
\nonumber\\
&-
\frac{g_\omega^2 n_0^2}{8\pi}
\int_{-\infty}^{0} dz
\int_{0}^{+\infty} dz'
\int d^2s\,
\frac{e^{-m_\omega r}}{r},
\label{eq:surface_yukawa}
\end{align}
where $r=\sqrt{s^2+(z-z')^2}$ and $n_{s,0}$ is the
scalar density of symmetric nuclear matter at saturation.
Notice that the signs of the contributions
are reversed relative to the original Yukawa potentials:
the loss of the attractive scalar interaction increases
the surface energy, while the loss of the repulsive
vector interaction reduces it.

Since both integrals in Eq.~\eqref{eq:surface_yukawa}
have the same mathematical structure, one can evaluate
them simultaneously for an arbitrary meson mass $m_i$,
with $i=\sigma,\omega$. Using cylindrical coordinates
in the plane parallel to the nuclear surface, one has:

\begin{align}
\int d^2s\,\frac{e^{-m_i r}}{r}
&=\frac{2\pi}{m_i}e^{-m_i|z-z'|}.
\end{align}

Since $z\leq 0$ and $z'\geq 0$, one has
$|z-z'|=z'-z$. Therefore, the remaining integrals
can be evaluated independently:

\begin{align}
&\frac{2\pi}{m_i}
\int_{-\infty}^{0}dz
\int_{0}^{+\infty}dz'\,e^{-m_i(z'-z)}\\
&=\frac{2\pi}{m_i}
\int_{-\infty}^{0}e^{m_i z}\,dz
\int_{0}^{+\infty}e^{-m_i z'}\,dz'
\nonumber\\
&=\frac{2\pi}{m_i^3}.
\end{align}

Substituting this result back into
Eq.~\eqref{eq:surface_yukawa}, one finally obtains
the surface tension associated with the Heaviside
density profile:

\begin{equation}
\tau_H =
\frac{g_\sigma^2 n_{s,0}^2}{4m_\sigma^3}
-\frac{g_\omega^2 n_0^2}{4m_\omega^3}.
\label{eq:tau_heaviside}
\end{equation}

Finally,  the surface
coefficient for the Heaviside density profile is
explicitly given by:

\begin{equation}
a_S=4\pi r_0^2\tau_H.
\label{eq:as_heaviside}
\end{equation}

Thus, once the Heaviside density profile and the bare
Yukawa potential approximation are adopted, the surface
coefficient is determined analytically, exclusively in
terms of quantities obtained from QHD.

\subsection*{Second Approach: Woods-Saxon}

A second approach consists of adopting a Woods--Saxon-type
density profile~\cite{Woods1954}, which introduces a finite surface
diffuseness $d$, allowing the nuclear density to decrease
smoothly from its saturation value to zero:

\begin{equation}
n(z)=\frac{n_0}{1+\exp(z/d)},
\label{eq:woods_saxon_profile}
\end{equation}
where $d$ controls the rate at which the density decreases
across the nuclear surface. In the limit $d\to 0^+$,
the Heaviside density profile is recovered.

Substituting the density profile given by Eq.~(\ref{eq:woods_saxon_profile})
into Eq.~(\ref{eq:surface_tension}), the surface tension associated with
the Woods--Saxon distribution becomes:

\begin{equation}
\tau_{\rm WS} =
\int_{-\infty}^{+\infty}
\left[
\mathcal{E}(z)-
\frac{\varepsilon(n_0)}{1+\exp(z/d)}
\right]dz.
\label{eq:tau_WS}
\end{equation}

Unlike the Heaviside density profile, the Woods--Saxon
distribution exhibits a continuous spatial variation
of the baryon density across the nuclear surface.
Consequently, the energy density $\mathcal{E}(z)$
must account not only for the local contribution of
homogeneous nuclear matter, $\varepsilon(n(z))$,
but also for the contributions arising from the
spatial gradients of the mesonic fields.

Within this approximation, the energy density can be
written as the sum of the local homogeneous matter
contribution and the leading-order gradient contributions
of the scalar and vector mesonic fields.
Following the relativistic energy density functionals
presented in Refs.~\cite{Centelles1998,DelEstal1999},
I retain the standard mesonic gradient terms while
evaluating the remaining contributions within the
local density approximation. The energy density
then reads:

\begin{equation}
\mathcal{E}(z)=\varepsilon(n(z))
+\frac{1}{2}
\left[
\left(\frac{d\sigma_0}{dz}\right)^2
-\left(\frac{d\omega_0}{dz}\right)^2
\right].
\label{eq:energy_density_gradient}
\end{equation}

Since the mesonic fields are evaluated locally from
the homogeneous nuclear matter solutions given by
Eqs.~(\ref{eq:fields_mfa}), their spatial dependence arises
exclusively through the density profile $n(z)$.
By applying the chain rule, one obtains:

\begin{equation}
\frac{d\sigma_0}{dz} =
\frac{d\sigma_0}{dn}\frac{dn}{dz},
\qquad
\frac{d\omega_0}{dz} =
\frac{d\omega_0}{dn}\frac{dn}{dz}.
\end{equation}

Therefore, the energy density can be rewritten as:

\begin{equation}
\mathcal{E}(z)=\varepsilon(n(z))
+\frac{1}{2}
\left[
\left(\frac{d\sigma_0}{dn}\right)^2
-\left(\frac{d\omega_0}{dn}\right)^2
\right]
\left(\frac{dn}{dz}\right)^2.
\label{eq:energy_density_chain}
\end{equation}

Remarkably, both $\varepsilon(n)$ and the derivatives
of the mesonic fields with respect to the baryon density
can be directly obtained from QHD calculations for
infinite homogeneous nuclear matter. The explicit
spatial dependence is introduced solely through the
assumed density profile $n(z)$. Consequently, there
is no need to solve spatially dependent meson field
equations. 
For convenience, I define the density-dependent
gradient coefficient $C(n)$ as:

\begin{equation}
C(n)=\frac{1}{2}
\left[
\left(\frac{d\sigma_0}{dn}\right)^2
-\left(\frac{d\omega_0}{dn}\right)^2
\right].
\label{eq:gradient_coefficient}
\end{equation}

The surface tension can then be expressed as:

\begin{equation}
\tau_{\rm WS} =
\int_{-\infty}^{+\infty}
\left[
\varepsilon(n(z))-\frac{\varepsilon(n_0)}{n_0}n(z)
+C(n)\left(\frac{dn}{dz}\right)^2
\right]dz,
\label{eq:tau_WS_gradient}
\end{equation}
where $n=n(z)$ is the Woods--Saxon density profile.
The spatial derivative of the baryon
density can be expressed directly in terms of
$n(z)$ as:

\begin{equation}
\frac{dn}{dz}=-\frac{n(z)}{d}
\left(1-\frac{n(z)}{n_0}\right).
\label{eq:WS_derivative}
\end{equation}

From Eq.~(\ref{eq:WS_derivative}), the spatial differential $dz$ can be
expressed in terms of the baryon density:

\begin{equation}
dz=-\frac{d}{n(1-n/n_0)}\,dn.
\label{eq:WS_differential}
\end{equation}

Using the boundary conditions given by Eq.~(\ref{eq:boundary_conditions}),
the integration over the spatial coordinate $z$ in
Eq.~(\ref{eq:tau_WS_gradient}) can be replaced by an integration over the
baryon density $n$. The surface tension then becomes:

\begin{align}
\tau_{\rm WS}={}&
d\int_0^{n_0}
\frac{\varepsilon(n)/n-\varepsilon(n_0)/n_0}
{1-n/n_0}\,dn
\nonumber\\
&+\frac{1}{d}\int_0^{n_0}
C(n)n\left(1-\frac{n}{n_0}\right)dn.
\label{eq:tau_WS_density}
\end{align}

The diffuseness parameter $d$ is then determined
variationally by minimizing the surface tension
$\tau_{\rm WS}$. Therefore, although the Woods--Saxon
density profile introduces an additional degree of
freedom, $d$ does not constitute a new free parameter
of the model. 
The minimization condition is given by:

\begin{equation}
\frac{\partial\tau_{\rm WS}}{\partial d}=0.
\label{eq:WS_minimization}
\end{equation}

One can finally obtain:

\begin{equation}
d=\left[
\frac{
\displaystyle\int_0^{n_0}
C(n)n\left(1-\frac{n}{n_0}\right)dn
}{
\displaystyle\int_0^{n_0}
\frac{\varepsilon(n)/n-\varepsilon(n_0)/n_0}
{1-n/n_0}\,dn
}
\right]^{1/2}.
\label{eq:WS_diffuseness}
\end{equation}

Substituting the variationally determined value of $d$
back into Eq.~(\ref{eq:tau_WS_density}), one finally obtains the surface
tension associated with the Woods--Saxon density
profile:

\begin{align}
\tau_{\rm WS}=2\Bigg[&
\int_0^{n_0}
\frac{\varepsilon(n)/n-\varepsilon(n_0)/n_0}
{1-n/n_0}\,dn
\nonumber\\
&\times\int_0^{n_0}
C(n)n\left(1-\frac{n}{n_0}\right)dn
\Bigg]^{1/2}.
\label{eq:tau_WS_final}
\end{align}

It is worth noting that the diffuseness parameter $d$
no longer appears explicitly in the final expression.
Thus,  the
surface tension is determined exclusively by the
properties of infinite homogeneous nuclear matter
predicted by QHD within the adopted gradient
approximation.

Finally, the surface coefficient associated with the
Woods--Saxon density profile is obtained directly
from Eq.~(\ref{eq:surface_coefficient}):

\begin{equation}
a_S=4\pi r_0^2\tau_{\rm WS}.
\label{eq:as_WS}
\end{equation}

Additional details can be found in Appendix~\ref{app:NemethBethe}.

\subsection{The Coulomb coefficient}

Unlike the volume and surface contributions, the Coulomb
term does not arise from the strong nuclear interaction,
but from the electrostatic repulsion between protons.
Within the liquid-drop picture, the nucleus is treated
as a uniformly charged sphere of radius
$R=r_0 A^{1/3}$, with a total electric charge $Q=Ze$.
The electrostatic energy of a uniformly charged sphere
is given by:

\begin{equation}
E_C=\frac{3}{5}\frac{Z^2\alpha}{R},
\end{equation}
where $\alpha=e^2/(4\pi)$ is the fine-structure
constant. To exclude the self-interaction of individual
protons, the factor $Z^2$ is replaced by $Z(Z-1)$,
yielding:

\begin{equation}
E_C=\frac{3}{5}\frac{Z(Z-1)\alpha}{R}.
\end{equation}

Using the relation $R=r_0 A^{1/3}$, one obtains:

\begin{equation}
E_C=\frac{3\alpha}{5r_0}
\frac{Z(Z-1)}{A^{1/3}}.
\end{equation}

By identifying this expression with the Coulomb term
of the Bethe--Weizs\"acker mass formula, the Coulomb
coefficient is directly obtained as:

\begin{equation}
a_C=\frac{3\alpha}{5r_0}.
\label{eq:coulomb_coefficient}
\end{equation}

\subsection{The asymmetry coefficient}

To determine the asymmetry coefficient, I consider two
different approaches, both accounting for nuclear surface
effects. In the first one, the asymmetry coefficient is
obtained from a weighted average of the density-dependent
symmetry energy $S(n)$, taking into account the spatial
variation of the baryon density $n(z)$. Although surface
effects are incorporated through the assumed density
profile, the resulting asymmetry coefficient remains
independent of the nuclear mass number $A$. This approach
follows the traditional prescription of the
Bethe--Weizs\"acker mass formula, in which all coefficients
are treated as constants, thus allowing for a more direct
comparison between the coefficients predicted by QHD and
those obtained from fits to experimental nuclear masses
and binding energies. In the second approach, nuclear
surface effects are incorporated through an explicit
dependence of the asymmetry coefficient on the mass
number $A$. This approach becomes particularly relevant
when describing the crust of neutron stars, where there
is an energetic competition between free neutrons and
nucleons bound within nuclear clusters. Since the free
neutron gas is described directly by QHD, the underlying
nuclear symmetry energy approaches $S_0$ as its density
approaches $n_0$. An artificially low value of $a_a$
would therefore underestimate the energy cost of isospin
asymmetry within nuclear clusters, introducing a spurious
energetic preference for the clustered phase over the
free neutron gas. A mass-dependent asymmetry coefficient
provides a more consistent description by recovering the
bulk symmetry energy $S_0$ in the limit $A\to\infty$.

\subsection*{First Approach: Mass-independent asymmetry coefficient}

In the first approach, I define the asymmetry coefficient
as a weighted average of the density-dependent symmetry
energy $S(n)$, using the baryon density itself as the
weighting function:

\begin{equation}
a_a =
\frac{\displaystyle\int_{-\infty}^{+\infty}
S(n(z))\,n(z)\left|\frac{dn}{dz}\right|dz}
{\displaystyle\int_{-\infty}^{+\infty}
n(z)\left|\frac{dn}{dz}\right|dz}.
\end{equation}

This prescription incorporates the contributions from
subsaturation densities present in a diffuse nuclear
surface, while assigning greater statistical weight to
higher baryon densities.

For the Heaviside distribution, since the derivative
of the Heaviside step function $\Theta(-z)$ is the Dirac
delta function $-\delta(-z)$, and the baryon density at
the inner side of the sharp interface is $n_0$, the
asymmetry coefficient reduces to the symmetry energy
at saturation:

\begin{equation}
a_a^{\rm H}=S(n_0)=S_0.
\end{equation}

This is, for instance, the value adopted in
Ref.~\cite{Glenbook}.

For the Woods--Saxon distribution, on the other hand,
the baryon density varies continuously across the
nuclear surface, and its derivative is given by:

\begin{equation}
\frac{dn}{dz}=-\frac{n_0}{d}
\frac{e^{z/d}}{(1+e^{z/d})^2}.
\end{equation}

Since the density is a monotonically decreasing
function of $z$, the integration can be performed
directly in terms of $n$, yielding:

\begin{equation}
a_a^{\rm WS}=
\frac{2}{n_0^2}\int_0^{n_0}nS(n)\,dn.
\end{equation}

It is worth emphasizing that this prescription does
not correspond to an average weighted by the actual
number of nucleons, which would be dominated by the
nuclear bulk. Instead, the additional factor
$|dn/dz|$ emphasizes the surface region, where the
baryon density varies spatially. Consequently, the
resulting asymmetry coefficient is independent of
both the surface diffuseness $d$ and the mass number
$A$. This limitation motivates the second approach,
in which the relative importance of the nuclear
surface with respect to the bulk explicitly depends
on $A$.

\subsection*{Mass-dependent asymmetry coefficient}

In the second approach, I follow the mass-dependent
prescription proposed by Danielewicz~\cite{Danielewicz2003},
in which the nuclear asymmetry is distributed between
the volume and the surface of the nucleus. Within this
framework, the asymmetry coefficient takes the form:

\begin{equation}
a_a(A)=\frac{S_0}{1+bA^{-1/3}},
\end{equation}
where $b$ is a dimensionless parameter given by the
ratio between the volume and surface symmetry
coefficients, thus characterizing the relative ability
of the nuclear surface to accommodate the neutron-proton
asymmetry.

\begin{figure}[htb]
\centering
\includegraphics[width=\columnwidth,height=0.62\columnwidth]{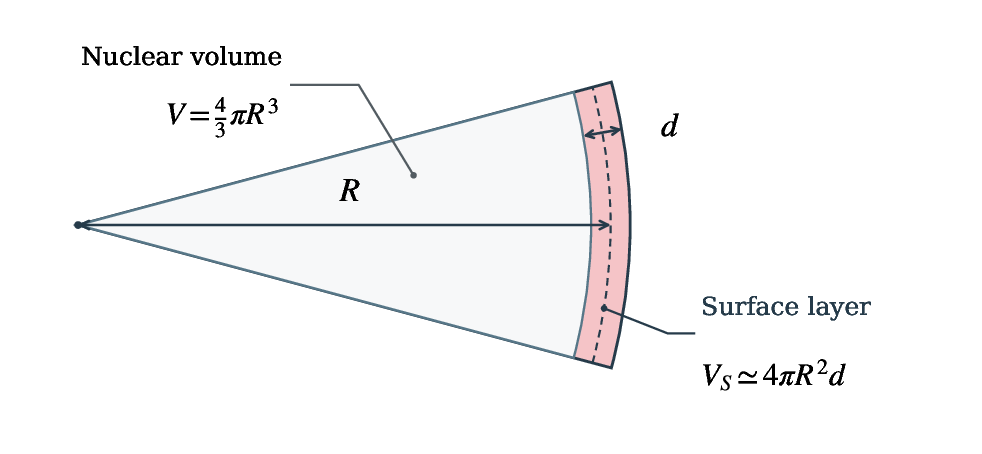}
\caption{Geometrical representation of the nuclear volume
and the surface layer of characteristic thickness $d$ in the
limit $d\ll R$. This geometrical approach yields $b=3d/r_0$,
with the $A^{-1/3}$ dependence emerging naturally.}
\label{fig:surface_geometry}
\end{figure}

In order to avoid introducing any additional free
parameter into the model, I follow a purely geometrical
approach, in which the relative surface contribution
is determined by the ratio between the effective volume
of the nuclear surface layer, whose characteristic
width $d$ has already been determined variationally in
the calculation of $a_S$, and the volume of the
spherical nucleus. In the limit $d\ll R$, these volumes
are given by $V_S\simeq 4\pi R^2d$ and $V=4\pi R^3/3$,
as illustrated in Fig.~\ref{fig:surface_geometry}.

Notice that the $A^{-1/3}$ dependence naturally emerges
from the geometrical ratio between the effective volume
of the nuclear surface layer and the total nuclear volume:

\begin{equation}
\frac{V_S}{V} \simeq \frac{3d}{R}
= \frac{3d}{r_0}A^{-1/3}.
\end{equation}

Therefore, the geometrical approaches leads to $b=3d/r_0$.
Of course, for the Heaviside distribution, $d=0$, and we recover $a_a = S_0$.

\subsection{The pairing coefficient}

Unlike the previous coefficients, the pairing coefficient
is associated with correlations between nucleons that
are not explicitly accounted for in the mean-field
description adopted in this work. Nevertheless, an
estimate of the strength of the pairing interaction
can be obtained directly from the meson-mediated
nucleon--nucleon interaction within QHD.
Although the pairing gap can, in principle, be
calculated within the BCS formalism, it is well known
that the direct use of meson-mediated interactions
from conventional QHD parametrizations in the pairing
channel tends to considerably overestimate the pairing
gap~\cite{Matsuzaki2001}. For this reason, I do not
pursue a BCS calculation here.

Instead of solving the BCS gap equation, I estimate
the pairing contribution by considering a contact
interaction between like nucleons, namely proton--proton
and neutron--neutron pairs. Since the interacting
nucleons carry the same isospin projection, the
isovector $\rho$ meson must also be included, in
addition to the $\sigma$ and $\omega$ mesons.
In the zero-range approximation, the finite-range
Yukawa interaction is replaced by a contact interaction
proportional to the three-dimensional Dirac delta
function:

\begin{equation}
\frac{e^{-m_i r}}{4\pi r}
\longrightarrow
\frac{1}{m_i^2}\delta^{(3)}(\mathbf{r}).
\end{equation}

Consequently, for pairs of like nucleons, the effective
interaction reduces to:

\begin{equation}
V(\mathbf{r})=
\left(
-\frac{g_\sigma^2}{m_\sigma^2}
+\frac{g_\omega^2}{m_\omega^2}
+\frac{g_\rho^2}{4m_\rho^2}
\right)\delta^{(3)}(\mathbf{r}).
\end{equation}

To account for the odd--even character of the nucleus,
I introduce the factor:

\begin{equation}
G=\frac{1}{2}\left[(-1)^Z+(-1)^N\right],
\end{equation}
which takes the values $+1$ for even--even nuclei,
$-1$ for odd--odd nuclei, and $0$ for nuclei with
an odd mass number $A$. The pairing energy is then estimated as:

\begin{equation}
\Delta=\frac{Gn_0}{2}
\left(
\frac{g_\sigma^2}{m_\sigma^2}
-\frac{g_\omega^2}{m_\omega^2}
-\frac{g_\rho^2}{4m_\rho^2}
\right).
\end{equation}

Notice that the sign of the pairing contribution
is naturally determined once the neutron and proton
numbers, $N$ and $Z$, are specified.
An important conceptual difference with respect to
the pairing term traditionally adopted in the literature
is that the present pairing contribution scales as
$A^{-1}$ rather than $A^{-1/2}$. This follows from the
contact interaction approximation, in which the matrix
element between single-particle states uniformly
distributed and normalized within the nuclear volume
$V$ is proportional to $V^{-1}$. Since $V=A/n_0$,
the inverse dependence on the mass number emerges
naturally. Consequently, I obtain:

\begin{equation}
\delta(Z,N)=\frac{\Delta}{A}.
\end{equation}

I was unable to formulate an internally consistent
prescription within the present framework that
reproduces the traditional $A^{-1/2}$ dependence.
Since one of the main objectives of this work is to
avoid introducing additional free parameters or
ad hoc parametrizations, I prefer to retain the
$A^{-1}$ dependence that emerges naturally from
the adopted approximation.

\subsection{Parametrizations and the mass formula coefficients}

In this section, I employ four different QHD
parametrizations to determine the coefficients of the
Bethe--Weizs\"acker mass formula, considering both the
Heaviside and Woods--Saxon density profiles and adopting
a mass-independent asymmetry coefficient $a_a$.
The selected parametrizations are L3$\omega\rho$~\cite{Lopes2022CTP} with
$L=44$ MeV~\cite{lopes2024PRCb,Lopes2024ApJ}, GM1~\cite{GlenPRL}, NL3~\cite{Lala1997}, and IU-FSU~\cite{IUFSU}. The results are presented in Tab.~\ref{tab:QHD_parameters}.
The investigation of the L3$\omega\rho$ parametrization
is particularly relevant, since this model was originally
developed with an exclusive focus on satisfying infinite
nuclear matter and astrophysical constraints~\cite{Lopes2022CTP} and, to
the best of my knowledge, has never been employed to
describe finite nuclei. The present analysis therefore
provides an additional test of the validity of this
parametrization beyond the domain for which it was
originally developed.

\begin{table*}[htb]
\centering
\caption{Parameters of the four QHD parametrizations
employed in this work and their predicted nuclear
matter properties at saturation. The nucleon mass
is fixed at $M=939$ MeV.}
\label{tab:QHD_parameters}
\begin{tabular*}{\textwidth}{@{\extracolsep{\fill}}lcccc}
\hline\hline
Parameter & L3$\omega\rho$ & GM1 & NL3 & IU-FSU \\
\hline
$m_\sigma$ (MeV) & 495 & 512 & 540 & 516 \\
$m_\omega$ (MeV) & 783 & 783 & 782.5 & 782.5 \\
$m_\rho$ (MeV)   & 770 & 770 & 763.0 & 763.0 \\[2pt]

$(g_\sigma/m_\sigma)^2$ (fm$^2$)
 & 12.108 & 11.785 & 15.738 & 16.026 \\
$(g_\omega/m_\omega)^2$ (fm$^2$)
 & 7.132 & 7.148 & 10.530 & 10.800 \\
$(g_\rho/m_\rho)^2$ (fm$^2$)
 & 8.400 & 4.412 & 5.324 & 12.353 \\[2pt]

$\kappa$ & 0.004138 & 0.002947 & 0.002055 & 0.001800 \\
$\lambda$ & $-0.003900$ & $-0.001070$ & $-0.002651$
 & 0.0000493 \\
$\xi$ & 0 & 0 & 0 & 0.0050 \\
$\Lambda_{\omega\rho}$ & 0.0515 & 0 & 0 & 0.0460 \\
\hline
\multicolumn{5}{c}{Nuclear matter properties at saturation} \\
\hline
$n_0$ (fm$^{-3}$) & 0.1555 & 0.1532 & 0.1482 & 0.1546 \\
$B/A$ (MeV) & $-16.25$ & $-16.32$ & $-16.24$ & $-16.40$ \\
$K$ (MeV) & 255 & 300 & 271 & 231 \\
$S_0$ (MeV) & 31.69 & 32.51 & 37.28 & 31.30 \\
$L$ (MeV) & 44 & 94 & 118 & 47 \\
$K_{\rm sym}$ (MeV) & $-108$ & 18 & 101 & 29 \\
$M^*/M$ & 0.696 & 0.700 & 0.595 & 0.609 \\
\hline\hline
\end{tabular*}
\end{table*}

For infinite homogeneous nuclear matter within the
mean-field approximation, once the ratios $(g_i/m_i)^2$
and the nonlinear coupling constants are specified,
all nuclear matter properties are fully determined.
The meson masses are therefore redundant as independent
parameters. This is no longer true for the semi-infinite
nuclear matter considered here~\cite{Centelles1998,DelEstal1999}, since the surface
coefficient explicitly depends on the individual
meson masses.

For the vector mesons, their physical masses are
generally adopted. The scalar $\sigma$ meson, on the
other hand, is only loosely associated with the
$f_0(500)$ resonance~\cite{PDG2020}, and its effective mass within
QHD can be readjusted to improve the description of
selected nuclear observables. In this work, the
$\sigma$ meson mass is readjusted to improve the
agreement between the predicted binding energies per
nucleon ($B/A$) of finite nuclei and the experimental
values provided by AME2020~\cite{AME2020}, while keeping the ratio
$(g_\sigma/m_\sigma)^2$ unchanged. Therefore, this
procedure leaves all results obtained for infinite
homogeneous nuclear matter completely unaltered,
including the equation of state and the nuclear
matter properties at saturation.

In Table~\ref{tab:BW_coefficients}, I present the
coefficients of the Bethe--Weizs\"acker mass formula
obtained for the four selected QHD parametrizations,
considering both the Heaviside and Woods--Saxon density
profiles. For comparison, I also present phenomenological
results from the modern literature, in which the mass
formula coefficients are extracted from experimental
nuclear data through statistical fitting procedures,
rather than being derived from an underlying model
of the nuclear interaction. In Ref.~\cite{Basu2006},
two different sets of coefficients are obtained by
independently minimizing the mean squared deviation
$\sigma^2$ and the quantity $\chi^2/N$, using the
experimentally measured atomic mass excesses of 2228
nuclei. While the former minimizes the squared absolute
deviations, the latter minimizes the squared relative
deviations between theoretical and experimental mass
excesses. More recently, in Ref.~\cite{Gjorgievska2024},
the coefficients were determined through a least-squares
fit to the experimental binding energies of 2548 nuclei
from the AME2020 database, employing the Newton--Raphson
method to solve the resulting system of equations.

\begin{table*}[htb]
\centering
\small
\caption{Bethe--Weizs\"acker mass formula coefficients
obtained from QHD for the Heaviside (H) and Woods--Saxon
(WS) density profiles, compared with phenomenological
coefficients from Refs.~\cite{Basu2006,Gjorgievska2024}.
All coefficients are given in MeV, except for $d$,
which is given in fm.}
\label{tab:BW_coefficients}
\begin{tabular*}{\textwidth}{@{\extracolsep{\fill}}lccccccccccc}
\hline\hline
& \multicolumn{2}{c}{L3$\omega\rho$}
& \multicolumn{2}{c}{GM1}
& \multicolumn{2}{c}{NL3}
& \multicolumn{2}{c}{IU-FSU}
& \multicolumn{2}{c}{Ref.~\cite{Basu2006}}
& Ref.~\cite{Gjorgievska2024} \\
\cline{2-3}\cline{4-5}\cline{6-7}\cline{8-9}\cline{10-11}
& H & WS & H & WS & H & WS & H & WS
& $\sigma^2$ & $\chi^2/N$ & AME2020 \\
\hline
$a_V$ & 16.25 & 16.25 & 16.32 & 16.32
      & 16.24 & 16.24 & 16.40 & 16.40
      & 15.41 & 15.78 & 15.25 \\
$a_S$ & 52.17 & 19.29 & 46.08 & 19.37
      & 46.03 & 19.56 & 54.22 & 20.18
      & 16.87 & 18.34 & 16.33 \\
$a_C$ & 0.749 & 0.749 & 0.745 & 0.745
      & 0.737 & 0.737 & 0.748 & 0.748
      & 0.695 & 0.710 & 0.684 \\
$a_a$ & 31.69 & 24.74 & 32.51 & 22.17
      & 37.28 & 24.88 & 31.30 & 25.24
      & 22.44 & 23.21 & 22.09 \\
$|\Delta|$ & 44.14 & 44.14 & 53.40 & 53.40
           & 56.70 & 56.70 & 32.61 & 32.61
           & 11.16$^{a}$ & 12.00$^{a}$ & 10.61$^{a}$ \\
$d$ & 0 & 0.455 & 0 & 0.426
    & 0 & 0.471 & 0 & 0.498 & -- & -- & -- \\
\hline\hline
\multicolumn{12}{l}{$^{a}$ Pairing coefficients associated
with the $A^{-1/2}$ dependence.}
\end{tabular*}
\end{table*}

Before comparing the theoretical predictions with
the phenomenological coefficients extracted from
experimental data, it is worth investigating the
influence of the assumed density profile on the
mass formula coefficients. The most striking
difference between the Heaviside and Woods--Saxon
distributions is observed in the surface coefficient
$a_S$. For the four parametrizations considered here,
the Heaviside distribution produces values ranging
from approximately 46 to 54 MeV, whereas the
Woods--Saxon distribution yields values between
19 and 21 MeV. The introduction of a finite surface
diffuseness therefore reduces the surface coefficient
by approximately 58--63\%, indicating that the
energetic cost of maintaining a sharp interface
between nuclear matter and the vacuum is considerably
higher than that of a diffuse surface within the
adopted approximations. The gradual decrease in the
baryon density allows the system to distribute the
energetic cost of forming the nuclear surface over
a finite spatial region.

These results strongly suggest that atomic nuclei
are intrinsically diffuse systems. Rather than being
merely a phenomenological correction introduced to
improve the description of experimental data, a finite
surface diffuseness emerges as an energetic requirement
within the variational approach adopted here. Indeed,
the existence of a minimum in the surface tension at
a finite value of $d$ reflects the competition between
the energetic cost associated with subsaturation
densities and that arising from the spatial gradients
of the mesonic fields.

A similar behavior is observed for the asymmetry
coefficient $a_a$. For the Heaviside distribution,
the absence of intermediate densities implies that
the energetic cost of isospin asymmetry is entirely
governed by the symmetry energy at saturation,
$S_0$. For the Woods--Saxon distribution, however,
the presence of subsaturation densities allows
isospin asymmetry to be accommodated at a lower
energetic cost, since the symmetry energy predicted
by the four QHD parametrizations decreases with
decreasing density in this region. Consequently,
the asymmetry coefficient is reduced by approximately
19--33\% with respect to the Heaviside distribution.
It is also remarkable that, despite the differences
among the symmetry energies at saturation, the
inclusion of a diffuse surface leads to a much
narrower range of asymmetry coefficients.

In contrast, the volume, Coulomb, and pairing
coefficients remain unchanged when the density
profile is modified, as expected from the
prescriptions adopted in this work. Thus, the
influence of the assumed spatial distribution
of nucleons is manifested exclusively through
the surface and asymmetry coefficients.

The preceding analysis provides a physical explanation
for why the Heaviside distribution is not an adequate
description of finite nuclei. Therefore, from this
point onward, the comparison between the theoretical
predictions and the phenomenological coefficients
extracted from experimental data will be restricted
to the Woods--Saxon distribution.

\begin{table*}[htb]
\centering
\small
\caption{Binding energy per nucleon $|B/A|$, in MeV,
predicted by the four QHD parametrizations using the
Woods--Saxon density profile and both prescriptions
for the asymmetry coefficient, compared with the
AME2020 data. The absolute percentage deviations
from the experimental values are given in parentheses.
Deviations below 0.05\% are rounded to 0.0\%.}
\label{tab:binding_energy}
\begin{tabular*}{\textwidth}{@{\extracolsep{\fill}}lccccccccc}
\hline\hline
& & \multicolumn{2}{c}{L3$\omega\rho$}
& \multicolumn{2}{c}{GM1}
& \multicolumn{2}{c}{NL3}
& \multicolumn{2}{c}{IU-FSU} \\
\cline{3-4}\cline{5-6}\cline{7-8}\cline{9-10}
Nucleus & AME2020~\cite{AME2020}
& $a_a$ & $a_a(A)$
& $a_a$ & $a_a(A)$
& $a_a$ & $a_a(A)$
& $a_a$ & $a_a(A)$ \\
\hline
$^{16}$O & 7.976
& 7.726 & 7.726 & 7.811 & 7.811
& 7.675 & 7.675 & 7.479 & 7.479 \\
(Deviation) & --
& (3.1\%) & (3.1\%) & (2.1\%) & (2.1\%)
& (3.8\%) & (3.8\%) & (6.2\%) & (6.2\%) \\[2pt]

$^{18}$O & 7.767
& 7.830 & 7.866 & 7.940 & 7.931
& 7.769 & 7.761 & 7.600 & 7.653 \\
(Deviation) & --
& (0.8\%) & (1.3\%) & (2.2\%) & (2.1\%)
& (0.0\%) & (0.1\%) & (2.2\%) & (1.5\%) \\[2pt]

$^{40}$Ca & 8.551
& 8.555 & 8.555 & 8.625 & 8.625
& 8.509 & 8.509 & 8.441 & 8.441 \\
(Deviation) & --
& (0.0\%) & (0.0\%) & (0.9\%) & (0.9\%)
& (0.5\%) & (0.5\%) & (1.3\%) & (1.3\%) \\[2pt]

$^{48}$Ca & 8.667
& 8.641 & 8.665 & 8.779 & 8.702
& 8.586 & 8.499 & 8.530 & 8.590 \\
(Deviation) & --
& (0.3\%) & (0.0\%) & (1.3\%) & (0.4\%)
& (0.9\%) & (1.9\%) & (1.6\%) & (0.9\%) \\[2pt]

$^{56}$Fe & 8.790
& 8.822 & 8.825 & 8.906 & 8.890
& 8.782 & 8.765 & 8.737 & 8.747 \\
(Deviation) & --
& (0.4\%) & (0.4\%) & (1.3\%) & (1.1\%)
& (0.1\%) & (0.3\%) & (0.6\%) & (0.5\%) \\[2pt]

$^{62}$Ni & 8.795
& 8.847 & 8.850 & 8.942 & 8.911
& 8.809 & 8.774 & 8.769 & 8.784 \\
(Deviation) & --
& (0.6\%) & (0.6\%) & (1.7\%) & (1.3\%)
& (0.2\%) & (0.2\%) & (0.3\%) & (0.1\%) \\[2pt]

$^{68}$Ni & 8.682
& 8.722 & 8.727 & 8.871 & 8.764
& 8.678 & 8.556 & 8.639 & 8.685 \\
(Deviation) & --
& (0.5\%) & (0.5\%) & (2.2\%) & (0.9\%)
& (0.1\%) & (1.5\%) & (0.5\%) & (0.0\%) \\[2pt]

$^{90}$Zr & 8.710
& 8.747 & 8.743 & 8.854 & 8.805
& 8.724 & 8.669 & 8.696 & 8.708 \\
(Deviation) & --
& (0.4\%) & (0.4\%) & (1.7\%) & (1.1\%)
& (0.2\%) & (0.5\%) & (0.2\%) & (0.0\%) \\[2pt]

$^{116}$Sn & 8.523
& 8.582 & 8.568 & 8.709 & 8.626
& 8.568 & 8.473 & 8.545 & 8.555 \\
(Deviation) & --
& (0.7\%) & (0.5\%) & (2.2\%) & (1.2\%)
& (0.5\%) & (0.6\%) & (0.3\%) & (0.4\%) \\[2pt]

$^{132}$Sn & 8.355
& 8.278 & 8.221 & 8.505 & 8.237
& 8.253 & 7.943 & 8.228 & 8.245 \\
(Deviation) & --
& (0.9\%) & (1.6\%) & (1.8\%) & (1.4\%)
& (1.2\%) & (4.9\%) & (1.5\%) & (1.3\%) \\[2pt]

$^{208}$Pb & 7.867
& 7.850 & 7.775 & 8.050 & 7.815
& 7.854 & 7.581 & 7.835 & 7.814 \\
(Deviation) & --
& (0.2\%) & (1.2\%) & (2.3\%) & (0.7\%)
& (0.2\%) & (3.6\%) & (0.4\%) & (0.7\%) \\
\hline
Mean deviation & --
& 0.72\% & 0.88\% & 1.78\% & 1.20\%
& 0.69\% & 1.63\% & 1.36\% & 1.17\% \\
\hline\hline
\end{tabular*}
\end{table*}

Turning now to the phenomenological coefficients,
it is interesting to note that all five coefficients
of the mass formula have decreased over the last two
decades, as can be seen by comparing the results
of Refs.~\cite{Basu2006} and \cite{Gjorgievska2024}.
Furthermore, the minimization of $\sigma^2$ in
Ref.~\cite{Basu2006} yields systematically closer
agreement with the more recent results than the
minimization of $\chi^2/N$.

Comparing now the results of Ref.~\cite{Gjorgievska2024}
with those obtained from the relativistic models,
one can notice that all four QHD parametrizations
systematically overestimate the coefficients of the
Bethe--Weizs\"acker mass formula (bearing in mind that
the pairing strength cannot be directly compared due
to its different dependence on the mass number $A$).
Among the four relativistic parametrizations, NL3
predicts the closest values to those of
Ref.~\cite{Gjorgievska2024} for $a_V$ and $a_C$,
while L3$\omega\rho$ provides the best agreement
for $a_S$, and GM1 for $a_a$.
Despite this fact,  the resulting contributions to $B/A$ largely compensate
each other (the excess in $a_V$ is offset by those in $a_S$, $a_C$, and $a_a$),
which explains the good agreement below. Note also that fitted coefficients
absorb effects not included here, such as shell and curvature contributions.

\section{Finite nuclei and the B/A}

In this section, I investigate the binding energy per
nucleon $B/A$ predicted by the four relativistic
parametrizations, adopting the Woods--Saxon density
profile and considering both prescriptions for the
asymmetry coefficient, namely a constant $a_a$ and a
mass-dependent $a_a(A)$. For this purpose, I select
eleven nuclei: $^{16}$O, $^{18}$O, $^{40}$Ca, $^{48}$Ca,
$^{56}$Fe, $^{62}$Ni, $^{68}$Ni, $^{90}$Zr, $^{116}$Sn,
$^{132}$Sn, and $^{208}$Pb. Although no specific
selection criterion has been imposed, many of these
nuclei are routinely employed as benchmarks in
relativistic nuclear structure calculations, as
illustrated by the original works introducing the
IU-FSU, NL3,  and FSUGold parametrizations
~\cite{Lala1997,FSUGold,IUFSU}. The theoretical predictions
are then compared with the experimental values
provided by the AME2020 database. 
These eleven nuclei are also used as benchmarks for
readjusting the scalar meson mass $m_\sigma$ in each
QHD parametrization, as discussed in the previous
section. The results are presented 
in Tab.~\ref{tab:binding_energy}.

With the exception of $^{16}$O and the predictions
for $^{132}$Sn and $^{208}$Pb obtained with the
mass-dependent asymmetry coefficient in the NL3
parametrization, all theoretical predictions deviate
from the experimental values by less than 3\%.
This is a remarkable level of agreement considering
the simplicity of the present approach, demonstrating
the robustness of the proposed formalism across
different relativistic parametrizations and a wide
range of nuclear masses. The results are particularly remarkable for the
L3$\omega\rho$ parametrization, which was originally
developed exclusively to describe homogeneous infinite
nuclear matter and neutron star properties, rather
than finite nuclei. Despite this, the mean percentage
deviation from the experimental binding energies
remains below 1\% for both prescriptions of the
asymmetry coefficient, further highlighting the
effectiveness of the proposed approach.
Furthermore, the results do not provide a conclusive
answer as to which prescription for the asymmetry
coefficient is more suitable for describing finite
nuclei. While L3$\omega\rho$ and NL3 yield smaller mean
deviations when a constant $a_a$ is adopted, GM1 and
IU-FSU exhibit better agreement with the experimental
data when the mass-dependent prescription $a_a(A)$
is employed.

\begin{figure}[htb]
\centering
\includegraphics[scale=.55, angle=270]{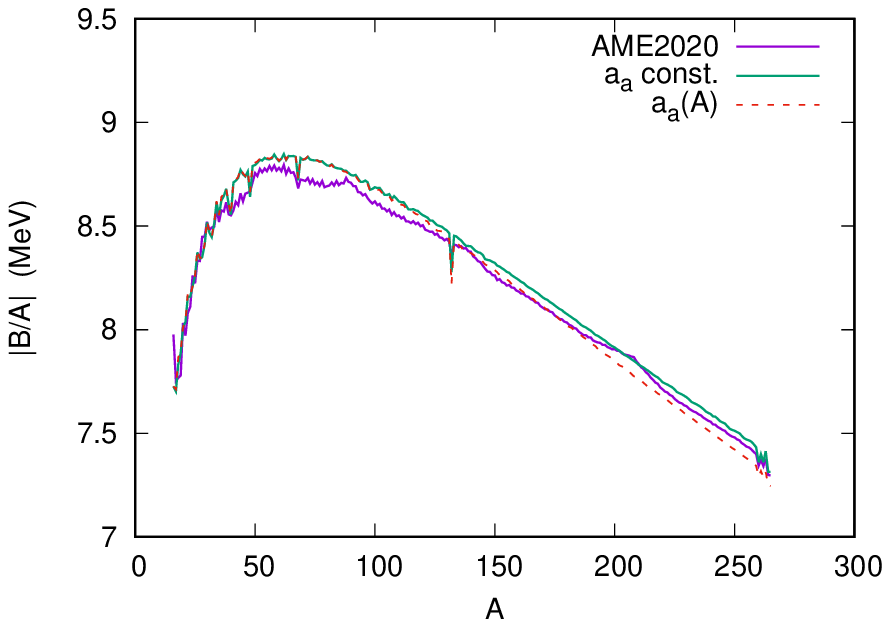} \\
\includegraphics[scale=.55, angle=270]{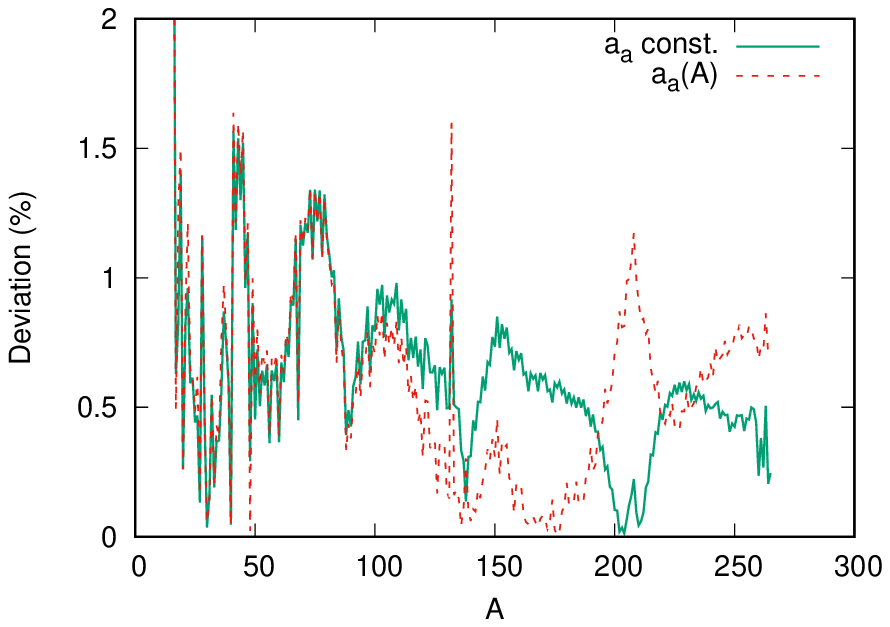}
\caption{Binding energy per nucleon $|B/A|$ (top) and
percentage deviations from the AME2020 data (bottom)
for the 250 selected nuclei, as predicted by the
L3$\omega\rho$ parametrization for both prescriptions
of the asymmetry coefficient.}
\label{fig:BoA}
\end{figure}

For the L3$\omega\rho$ parametrization, I extend the
calculation of $B/A$ to 250 nuclei, spanning consecutive
mass numbers from $A=16$ ($^{16}$O) to $A=265$
($^{265}$Hs). Besides the nuclei already presented
in Table~\ref{tab:binding_energy}, for each mass number
$A$, I select the isobar with the lowest experimentally
determined atomic mass excess, thus favoring nuclei
closer to the valley of beta stability. The results 
are displayed in Fig.~\ref{fig:BoA}.

As can be seen in the upper panel of
Fig.~\ref{fig:BoA}, both prescriptions qualitatively
reproduce the experimental behavior of the binding
energy per nucleon, including the characteristic
maximum in the iron-group region and the subsequent
decrease toward heavier nuclei. The differences
between the two prescriptions become appreciable
only for $A\gtrsim 100$. For heavier nuclei, the
constant asymmetry coefficient tends to overestimate
the nuclear binding, whereas the mass-dependent
prescription $a_a(A)$ tends to underestimate it.
Nevertheless, as shown in the lower panel of
Fig.~\ref{fig:BoA}, both prescriptions exhibit
remarkably small deviations from the AME2020 data
over the entire mass range investigated.
With the exception of $^{16}$O, all nuclei exhibit
deviations below 2\% from the AME2020 values
reported in Ref.~\cite{AME2020} for both prescriptions
of the asymmetry coefficient. Moreover, out of the
250 nuclei considered, 246 exhibit deviations below
1.5\% and 225 below 1\% when a constant $a_a$ is
adopted, whereas 245 exhibit deviations below 1.5\%
and 222 below 1\% when the mass-dependent prescription
$a_a(A)$ is employed.

The mean absolute percentage deviations over the
250 nuclei are 0.62\% and 0.59\% for the constant
and mass-dependent asymmetry coefficients,
respectively. Although both prescriptions provide
a remarkable level of agreement with the AME2020
data, a slightly better overall description is
obtained when the mass-dependent prescription
$a_a(A)$ is adopted.

\section{The beyond: Into the crust of neutron stars}

\subsection{The outer and inner crust}

In this section, I extend the formalism developed so far
to construct the equation of state (EOS) of the neutron
star crust, using the Bethe--Weizs\"acker mass formula
whose coefficients are determined directly from QHD.

The crust of a cold neutron star is characterized by
the spatial inhomogeneity of its nuclear matter. In the
outer crust, nucleons are confined within atomic nuclei,
which are arranged in a Coulomb lattice, typically
assumed to have a body-centered cubic (bcc) structure.
These nuclei are immersed in a nearly uniform gas of
highly degenerate electrons, whose number density is
determined by the condition of electric charge
neutrality~\cite{BPS,Chamel2008}.

Under the assumption of cold catalyzed matter, the
composition of the crust is determined by the condition
of thermodynamic equilibrium. At a given baryon density,
the energetically favored nuclear species is the one
that minimizes the total energy per baryon, accounting
for the nuclear, electronic, and Coulomb lattice
contributions. As the baryon density increases, the
relative importance of these contributions changes,
and a different nuclear species may become energetically
favored. Consequently, the outer crust consists of a
sequence of layers, each characterized, within the
one-component approximation, by a particular nucleus
with atomic number $Z$ and mass number
$A$~\cite{BPS,Chamel2020}.

The evolution of the nuclear composition with increasing
density is largely governed by the competition between
the energy of the degenerate electron gas and the nuclear
symmetry energy. As the density increases, the electron
Fermi energy also increases, making it energetically
favorable to reduce the electron fraction through
electron captures. Owing to charge neutrality, this
reduction is accompanied by a decrease in the proton
fraction $Z/A$, favoring increasingly neutron-rich
nuclei. On the other hand, the asymmetry term of the
Bethe--Weizs\"acker mass formula penalizes large
differences between the neutron and proton numbers,
opposing this tendency~\cite{RocaMaza2008}.

Eventually, a density is reached at which it becomes
energetically favorable for a fraction of the neutrons
to remain unbound, forming a neutron gas surrounding
the nuclear clusters. This phenomenon, known as neutron
drip, marks the transition from the outer to the inner
crust~\cite{BBP,Chamel2008}.

For a given baryon density $n$ below the neutron drip
threshold, where all nucleons are confined within
atomic nuclei, the total energy density of the crust
can be written as:

\begin{equation}
\varepsilon_{\rm crust} =
\frac{n}{A}\left[M(A,Z)+E_L+E_{\rm FS}\right]
+\varepsilon_e,
\end{equation}
where $n/A$ is the number density of nuclei, $M(A,Z)$
is the nuclear mass obtained from the Bethe--Weizs\"acker
mass formula, $E_L$ is the Coulomb lattice energy per
nucleus, $E_{\rm FS}$ accounts for the finite-size
correction to the lattice energy, and $\varepsilon_e$
is the energy density of the degenerate electron gas.
The nuclear mass $M(A,Z)$ explicitly depends on the
coefficients of the Bethe--Weizs\"acker mass formula,
which, in turn, have been determined from QHD in the
previous sections. Therefore:

\begin{equation}
\begin{split}
&M(A,Z) ={} ZM_p + NM_n - a_V A + a_S A^{2/3} \\
&+ a_C\frac{Z(Z-1)}{A^{1/3}}
+ a_a(A)\frac{(A-2Z)^2}{A} 
- \frac{\Delta}{A},
\end{split}
\end{equation}
where $M_p$ and $M_n$ are the proton and neutron
rest masses, respectively, and $N=A-Z$.
In the present calculation, I explicitly adopt the
mass-dependent prescription for the asymmetry coefficient,
$a_a(A)$, since the mass number of nuclear clusters in
the neutron star crust can exceed $A=300$. In this regime,
an underestimation of the asymmetry coefficient would
artificially reduce the energy cost of accommodating
neutron-rich matter within nuclear clusters, thereby
favoring the clustered phase over the free neutron gas.

The Coulomb lattice energy per nucleus, $E_L$, is
calculated assuming a body-centered cubic (bcc) lattice
of pointlike nuclei immersed in a uniform electron
background~\cite{BPS,Chamel2008}:

\begin{equation}
E_L = -C_{\rm M}\frac{Z^2\alpha}{R_{\rm WS}},
\end{equation}
where $C_{\rm M}=0.896$ is the Madelung constant
of the bcc lattice~\cite{Sato1997}, and $R_{\rm WS}$ is the radius
of the spherical Wigner--Seitz cell, given by:

\begin{equation}
R_{\rm WS} =
\left(\frac{3A}{4\pi n}\right)^{1/3}.
\end{equation}

The finite-size correction, $E_{\rm FS}$, accounts for
the spatial extension of the nuclear charge distribution.
Assuming a uniformly charged spherical nucleus of radius
$R_N$, the finite-size contribution to the lattice energy
in the Wigner--Seitz approximation is given
by~\cite{Sato1997}:

\begin{equation}
E_{\rm FS} =
\frac{3}{10}\frac{Z^2\alpha}{R_{\rm WS}}
\left(\frac{R_N}{R_{\rm WS}}\right)^2.
\end{equation}
which, using $R_N=r_0A^{1/3}$ and the definition of
the Coulomb coefficient $a_C$, can be rewritten as:

\begin{equation}
E_{\rm FS} =
\frac{a_C}{2}\frac{Z^2}{A^{1/3}}\frac{n}{n_0}.
\end{equation}

Once all contributions to the energy density have been
determined, the equilibrium nuclear composition of the
outer crust can be obtained. For a given baryon density
$n$, the energetically favored nucleus is determined
by minimizing the total energy per baryon with respect
to the mass number $A$ and the atomic number $Z$,
subject to the condition of electric charge neutrality:

\begin{equation}
n_e = Zn_N = \frac{Z}{A}n,
\end{equation}

where $n_N=n/A$ is the number density of nuclei.
The corresponding stationarity conditions are given by:

\begin{equation}
\left(\frac{\partial (\varepsilon_{\rm crust}/n)}
{\partial A}\right)_{n,Z}=0,
\qquad
\left(\frac{\partial (\varepsilon_{\rm crust}/n)}
{\partial Z}\right)_{n,A}=0.
\end{equation}

Following the prescription adopted in CUTER v2~\cite{Davis2024,Davis2025}, both
$A$ and $Z$ are treated as continuous variables, and
the pairing contribution is neglected throughout the
minimization procedure. This choice is further motivated
by preliminary calculations indicating that the inclusion
of the pairing term may lead to local decreases in pressure
with increasing baryon density.

Once the equilibrium values of $A$ and $Z$ have been
determined, the pressure of the outer crust can be
calculated from the thermodynamic relation:

\begin{equation}
p = n^2\frac{\partial}{\partial n}
\left(\frac{\varepsilon_{\rm crust}}{n}\right)_{A,Z}.
\end{equation}

Since $M(A,Z)$ is independent of the baryon density,
while $E_L\propto n^{1/3}$ and $E_{\rm FS}\propto n$,
the pressure is given by:

\begin{equation}
p = p_e + \frac{n}{A}
\left(\frac{E_L}{3}+E_{\rm FS}\right),
\end{equation}

where $p_e$ is the pressure of the degenerate electron
gas, given by:

\begin{equation}
p_e = \mu_e n_e-\varepsilon_e.
\end{equation}

As the baryon density increases, the equilibrium nuclei
become increasingly neutron-rich. Eventually, a point
is reached at which it becomes energetically favorable
for a fraction of the neutrons to remain unbound,
giving rise to the neutron drip phenomenon.

The neutron drip threshold can be determined by
considering the Gibbs free energy per baryon at zero
temperature~\cite{Chamel2008,Chamel2020}:

\begin{equation}
g = \frac{\varepsilon_{\rm crust}+p}{n}.
\end{equation}

At the onset of neutron drip, the Gibbs free energy
per baryon becomes equal to the chemical potential of
the free neutron gas in the limit of vanishing neutron
density, which corresponds to the neutron rest mass.
Therefore, substituting the expressions for the energy
density and pressure into the above equation, the
neutron drip condition reads:

\begin{equation}
g = \frac{1}{A}\left[
M(A,Z)+Z\mu_e+\frac{4}{3}E_L
+2E_{\rm FS}\right]=M_n.
\end{equation}

The onset of neutron drip marks the beginning of the
inner crust, where nuclear clusters coexist with a gas
of unbound neutrons and a degenerate electron gas.
The contribution of the free neutrons must therefore
be included in the EOS. The total energy density and
pressure of the inner crust are now given by~\cite{BBP}:

\begin{equation}
\begin{split}
\varepsilon_{\rm crust} ={}&
n_N\left[M(A,Z)+E_L+E_{\rm FS}\right] \\
&+\varepsilon_e+(1-u)\varepsilon_n,
\end{split}
\end{equation}

\begin{equation}
p = p_e+p_n+n_N
\left(\frac{E_L}{3}+E_{\rm FS}\right),
\end{equation}
where $\varepsilon_n$ and $p_n$ are the energy density and pressure of the free neutron gas, respectively, both calculated directly from QHD in the mean-field
approximation. Since the same underlying nuclear
interaction determines both the coefficients of the
Bethe--Weizs\"acker mass formula and the EOS of the
surrounding neutron gas, the two coexisting phases
are consistently described within the same theoretical
framework. The quantity $u$ represents the volume
fraction occupied by the nuclear clusters, so that
only a fraction $(1-u)$ of the total volume is
available to the free neutrons.

In the inner crust, in addition to determining the
equilibrium values of $A$ and $Z$, it is also necessary
to determine the equilibrium fraction of free neutrons,
$x$, defined as the ratio between the number of unbound
neutrons and the total number of baryons. Therefore,
an additional stationarity condition must be imposed:

\begin{equation}
\left(\frac{\partial (\varepsilon_{\rm crust}/n)}
{\partial x}\right)_{n,A,Z}=0.
\end{equation}

The three stationarity conditions are solved
simultaneously at each baryon density $n$, subject
to baryon number conservation and electric charge
neutrality. However, owing to the incompressible nature
of the nuclear drop, some parametrizations exhibit
a tendency to minimize the energy per baryon in the
inner crust by reducing $A$ as the baryon density
increases. In CUTER v2, this behavior is avoided
through a reduction of the effective volume coefficient
$a_V$, a mechanism absent in the present simplified
model, in which $a_V$ is fixed at its saturation value.
Therefore, I impose the additional constraint that
$A$ cannot decrease with increasing baryon density
throughout the inner crust, thereby reproducing the
qualitative behavior observed in CUTER v2.

In terms of the free neutron fraction $x$, the fraction
of baryons bound within nuclear clusters is simply
$(1-x)$. Although the nuclear mass coefficients are
obtained using a diffuse Woods--Saxon density profile,
the effective volume of each nuclear cluster is defined
in terms of the saturation density $n_0$. In this sense,
I treat nuclear clusters as incompressible spherical
droplets with an equivalent sharp radius
$R_N=r_0A^{1/3}$, while the effects of surface
diffuseness are already incorporated into the surface
and asymmetry coefficients. Consequently, the volume
fraction occupied by the nuclear clusters is given by:

\begin{equation}
u = \frac{(1-x)n}{n_0}.
\end{equation}

The electron fraction, determined by electric charge
neutrality, is given by:

\begin{equation}
Y_e = \frac{n_e}{n} = \frac{Z}{A}(1-x).
\end{equation}

Finally, since the free neutrons occupy only the
fraction $(1-u)$ of the total volume, their local
number density is given by:

\begin{equation}
n_g = \frac{xn}{1-u}.
\end{equation}

The presence of free neutrons also modifies the number
density of nuclear clusters, which is now given by:\\
$n_N = (1-x)n/A$.
Consequently, the radius of the Wigner--Seitz cell
becomes:

\begin{equation}
R_{\rm WS} =
\left(\frac{3A}{4\pi(1-x)n}\right)^{1/3},
\end{equation}
which, in turn, modifies the Coulomb lattice energy
$E_L$ and the finite-size correction $E_{\rm FS}$.
The latter can now be conveniently expressed in terms
of the volume fraction occupied by the nuclear clusters:

\begin{equation}
E_{\rm FS} =
\frac{a_C}{2}\frac{Z^2}{A^{1/3}}u.
\end{equation}

\subsection{The crust--core transition}

As the baryon density increases, the energetic advantage
of forming nuclear clusters gradually decreases.
Eventually, homogeneous nuclear matter in
$\beta$-equilibrium becomes energetically favored over
the clustered phase, marking the transition from the
inner crust to the stellar core.

In the present work, I determine the crust--core
transition by directly comparing the energy per baryon
of the two competing phases at the same baryon
density, as done, for instance, in Refs.~\cite{Davis2024, Shen2002,Sharma2015,Carreau2019EPJA,Davis2025}.
At a given baryon density $n$, homogeneous nuclear
matter becomes energetically favored over the
clustered phase whenever:

\begin{equation}
\left(\frac{E}{A}\right)_{\rm core}
<
\left(\frac{E}{A}\right)_{\rm crust}.
\end{equation}
where $(E/A)_{\rm core}$ is calculated directly from
homogeneous nuclear matter within QHD in the mean-field
approximation, under the conditions of $\beta$-equilibrium
and electric charge neutrality~\cite{LopesUNIVERSE2025}.

Since the criterion adopted here does not correspond
to a Maxwell construction, the equality of the energy
per baryon of both phases does not necessarily imply
the equality of their pressures. Consequently, a
pressure drop may occur at the crust--core transition,
leading to a mechanically unstable EOS.

To circumvent this difficulty, I introduce a numerical
matching procedure between the crust and core EOSs.
Starting from the crust--core transition density
$n_{\rm cc}$, I search for the lowest density in the
homogeneous phase for which a fifth-degree polynomial
in $\varepsilon$ can simultaneously reproduce the
pressure and its first and second derivatives at both
ends of the matching interval, while satisfying the
conditions of mechanical stability and causality:

\begin{equation}
0 < \frac{dp}{d\varepsilon} \leq 1.
\end{equation}

Once an admissible interval has been determined,
the two EOSs are connected through a power-law
interpolation of the form:

\begin{equation}
p(\varepsilon) = a+b\varepsilon^{4/3}, \label{powerlaw}
\end{equation}
where the coefficients $a$ and $b$ are determined
by requiring the continuity of the pressure at both
ends of the matching interval.
For three of the four parametrizations considered in
this work, the matching procedure requires a very
narrow density interval, with
$\delta n=n_2-n_{\rm cc}<0.004$ fm$^{-3}$, while
for the IU-FSU parametrization,
$\delta n\simeq 0.019$ fm$^{-3}$.

The formalism developed in this work thus provides
a unified description of the neutron star crust and
core, since the same QHD parametrization determines
the coefficients of the Bethe--Weizs\"acker mass
formula describing finite nuclei, the EOS of the free
neutron gas in the inner crust, and the EOS of
homogeneous nuclear matter in $\beta$-equilibrium
in the stellar core. In this way, the properties of
infinite nuclear matter, finite nuclei, and neutron
stars are connected within a common theoretical
framework, without introducing any additional free
parameters in the construction of the crust.

\begin{figure*}[htb]
\centering
\includegraphics[width=0.81\textwidth]{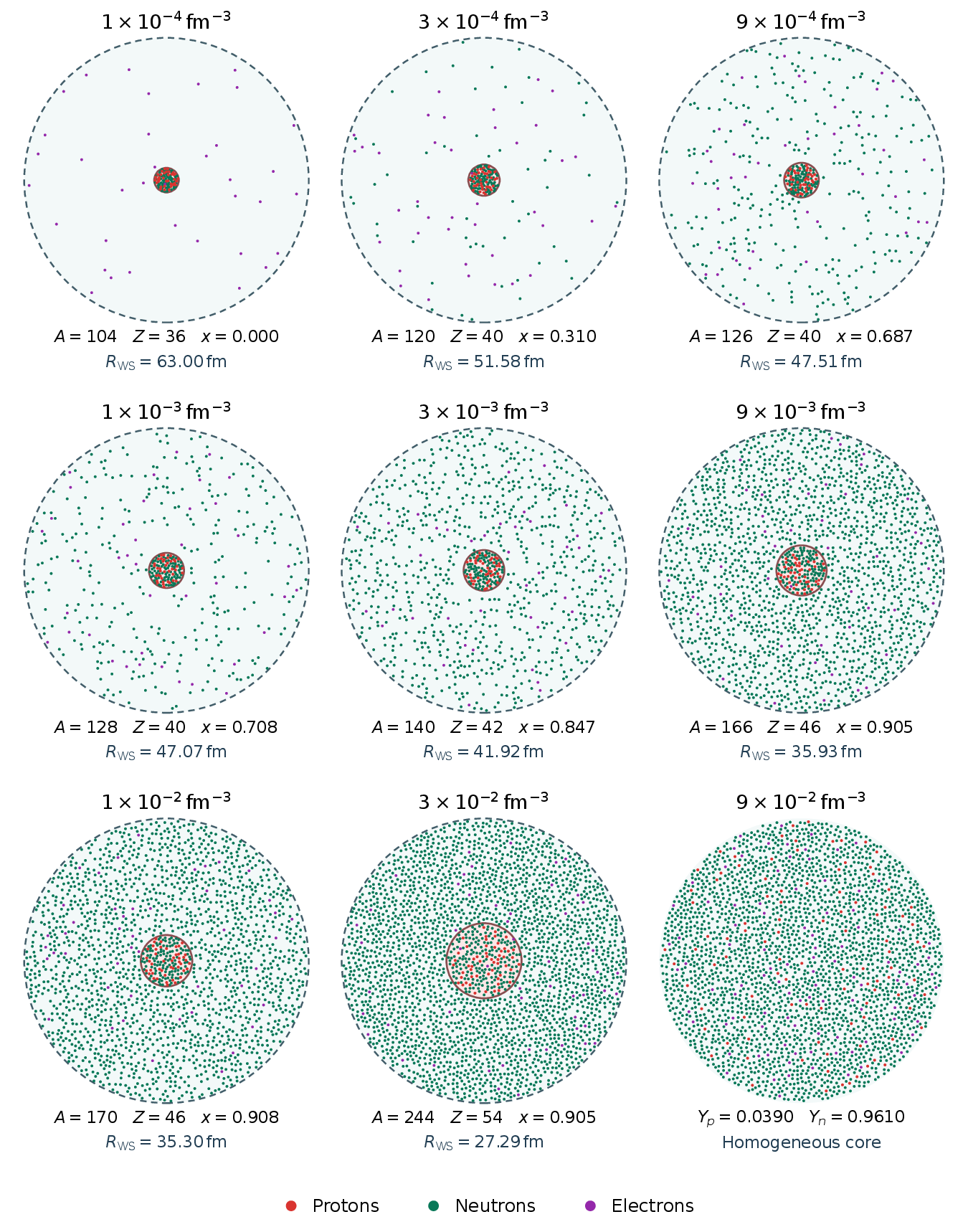}
\caption{Schematic representation of the evolution of
neutron star matter predicted by the L3$\omega\rho$
parametrization at different baryon densities.
The Wigner--Seitz cell radii are individually normalized
for visualization, preserving the relative dimensions
of the nuclear clusters within each cell.
The particle sizes are illustrative. Both the volume fraction occupied by nuclear clusters, $u$, and the free neutron fraction, $x$, are represented
to scale.}
\label{fig:WS}
\end{figure*}

\subsection{Numerical Results}

\begin{table*}[htb]
\centering
\small
\caption{Neutron drip and crust--core transition properties
predicted by the present model (BW) and CUTER v2 using a
second-order expansion of the nuclear metamodel.
All densities are given in fm$^{-3}$ and pressures in
MeV/fm$^{3}$. The density interval associated with
the numerical interpolation is denoted by $\delta n$.}
\label{tab:crust_transition}
\begin{tabular*}{\textwidth}{@{\extracolsep{\fill}}llccccc}
\hline\hline
Model & Method & $n_{\rm drip}$ & $P_{\rm drip}$
& $n_{\rm cc}$ & $P_{\rm cc}$ & $\delta n$ \\
\hline
L3$\omega\rho$ & BW
& $1.78\times10^{-4}$ & $3.36\times10^{-4}$
& $6.21\times10^{-2}$ & 0.310 & $0.35\times10^{-2}$ \\
& CUTER
& $2.49\times10^{-4}$ & $4.80\times10^{-4}$
& $6.86\times10^{-2}$ & 0.202 & $0.04\times10^{-2}$ \\
\hline
GM1 & BW
& $1.72\times10^{-4}$ & $3.29\times10^{-4}$
& $3.40\times10^{-2}$ & 0.036 & $0.32\times10^{-2}$ \\
& CUTER
& $2.91\times10^{-4}$ & $5.18\times10^{-4}$
& $5.87\times10^{-2}$ & 0.252 & $1.02\times10^{-2}$ \\
\hline
NL3 & BW
& $1.38\times10^{-4}$ & $2.68\times10^{-4}$
& $2.81\times10^{-2}$ & 0.036 & $0.19\times10^{-2}$ \\
& CUTER
& $2.59\times10^{-4}$ & $4.84\times10^{-4}$
& $4.25\times10^{-2}$ & 0.141 & $0.57\times10^{-2}$ \\
\hline
IU-FSU & BW
& $1.86\times10^{-4}$ & $3.46\times10^{-4}$
& $7.31\times10^{-2}$ & 0.272 & $1.93\times10^{-2}$ \\
& CUTER
& $2.59\times10^{-4}$ & $4.91\times10^{-4}$
& $7.79\times10^{-2}$ & 0.125 & $0.03\times10^{-2}$ \\
\hline\hline
\end{tabular*}
\end{table*}

Before proceeding to a quantitative analysis of the
four parametrizations, I first present in
Fig.~\ref{fig:WS} a schematic representation
of the evolution of the Wigner--Seitz (WS) cells for the
L3$\omega\rho$ model at selected baryon densities $n$.
Both the volume fraction occupied by nuclear clusters,
$u$, and the free neutron fraction, $x$, are represented
to scale. The WScell radii are individually normalized
for visualization, preserving the relative dimensions
of the nuclear clusters within each cell
(since $n$ is fixed, the radius of the WS cell varies).
As neutrons are considerably more abundant
than protons, the latter are depicted with a diameter
5\% larger than that of neutrons to facilitate their
identification within the nuclear clusters.

At relatively low baryon densities, the WS cell
contains a small nuclear cluster with a mass
number of around $A=100$, surrounded by a degenerate
electron gas, with no free neutrons. As the baryon
density increases, the neutron drip threshold is
reached and free neutrons begin to populate the WS
cell. Although the nuclear cluster continues to grow
and occupies an increasing fraction of the WS cell
volume, free neutrons rapidly become the dominant
baryonic component. At $n=3\times10^{-4}$ fm$^{-3}$,
free neutrons already account for approximately 30\%
of the total baryon number. This fraction exceeds 68\%
at $n=9\times10^{-4}$ fm$^{-3}$ and reaches more than
90\% at $n=1\times10^{-2}$ fm$^{-3}$. Meanwhile,
the ratio between the nuclear cluster radius
and the WS cell radius increases from 11.0\% to 12.2\%
and 18.1\%, respectively. Finally, when the energy
per baryon of homogeneous nuclear matter becomes
lower than that of the clustered phase, the nuclear
clusters dissolve, marking the transition to the
homogeneous core.

\begin{figure*}[ht]
\begin{tabular}{ccc}
\centering 
\includegraphics[scale=.55, angle=270]{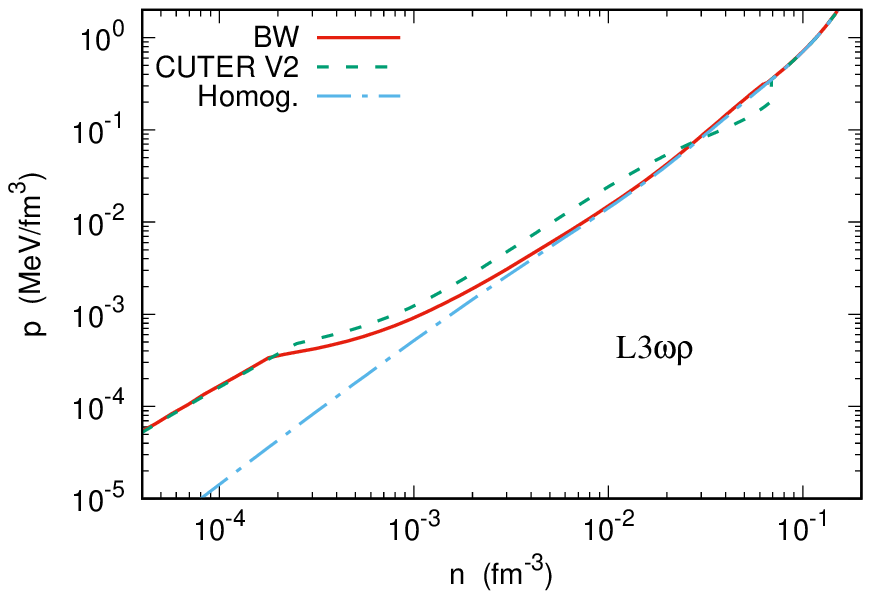} &
\includegraphics[scale=.55, angle=270]{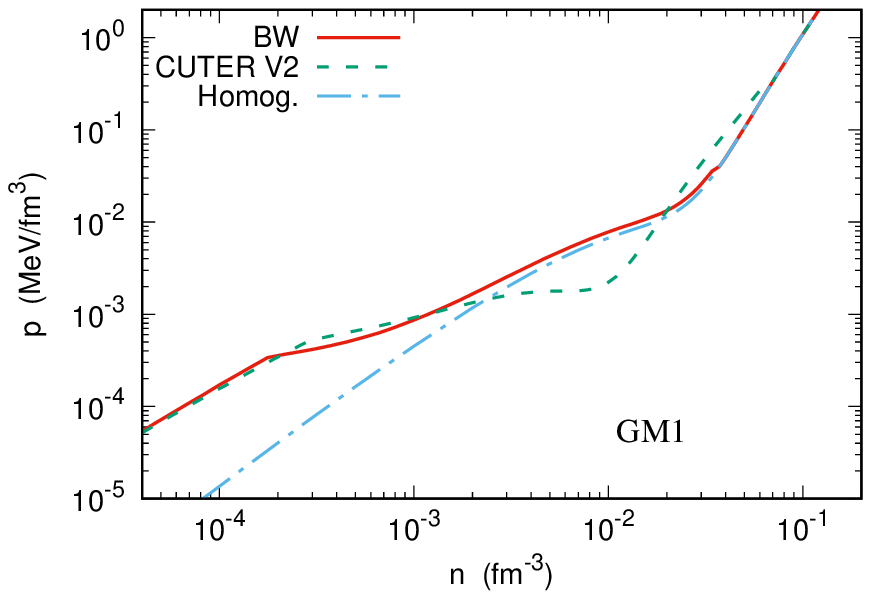} \\
\includegraphics[scale=.55, angle=270]{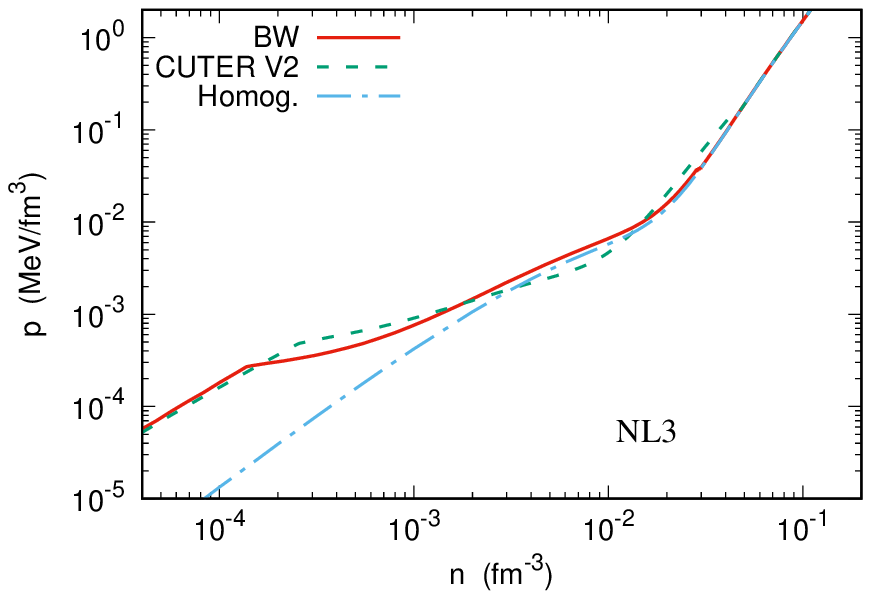} &
\includegraphics[scale=.55, angle=270]{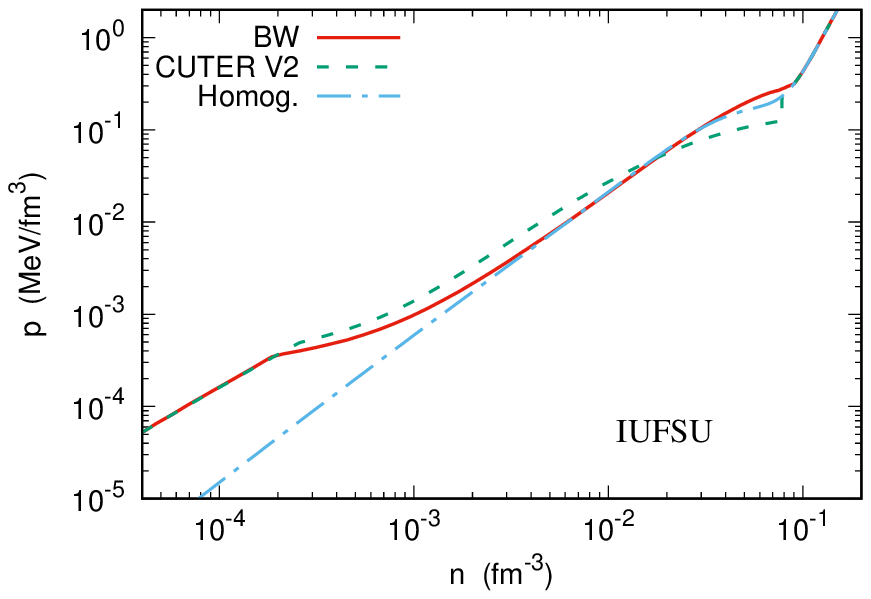}\\
\end{tabular}
\caption{Pressure as a function of the baryon density
for the four QHD parametrizations, comparing the
neutron star crust described by the present BW model
(solid lines) with that obtained using CUTER v2
(dashed lines). The results for homogeneous matter
in $\beta$ equilibrium (dotted lines) are also
shown for comparison.} \label{eoss}
\end{figure*}

I now calculate the properties of the neutron star crust
using the formalism developed in this work and compare
them with the results obtained using CUTER v2~\cite{Davis2024,Davis2025},
adopting a second-order expansion of the nuclear metamodel.
I begin by analyzing the properties at the neutron drip
threshold and at the crust--core transition.
The results are displayed in Tab.~\ref{tab:crust_transition}.

The most striking difference between the two approaches
is that the present model systematically predicts lower
values for both the neutron drip and crust--core
transition densities. It is perhaps not surprising
that the largest discrepancies occur for the GM1 and
NL3 parametrizations, which exhibit the largest values
of the symmetry energy slope $L$, since the present
mass formula does not explicitly incorporate this
quantity. Notably, GM1 and NL3 also exhibit the widest
density intervals associated with the numerical
interpolation within CUTER v2, with $\delta n$ of the
order of $10^{-2}$ fm$^{-3}$.

The differences between the present model and CUTER v2
can be attributed, at least in part, to the absence of
an explicit curvature term and to the assumption of
incompressible nuclear droplets. Although the latter
approximation could, in principle, be relaxed by
introducing a quadratic correction to the volume
energy governed by the nuclear incompressibility $K$,
preliminary calculations showed that, although the
inclusion of compressibility brought the neutron drip
predictions closer to those obtained with CUTER v2,
it excessively favored the clustered phase,
deteriorating the overall results and compromising
the crust--core transition. Regarding the curvature
contribution, its inclusion following the prescription
adopted by CUTER v2 would require several additional
phenomenological assumptions and parameters that
cannot be directly derived from the present QHD
framework, as evidenced by the functional form of
the curvature tension $\sigma_{\rm curv}$
itself~\cite{Davis2025}. Such a procedure would be
inconsistent with the main scope of the present work,
which is to develop a self-contained formalism based
on QHD without introducing additional free parameters.
Therefore, I opted to retain the original incompressible
liquid-drop description without an explicit curvature
term, preserving the simplicity of the proposed model.

I now compare, for the four QHD parametrizations,
the EOSs predicted by the BW model, CUTER v2,
and homogeneous nuclear matter. The results are presented in Fig.~\ref{eoss}.

First, it is worth mentioning that although the outer
crust EOS is calculated down to densities as low as
$10^{-9}$ fm$^{-3}$, I chose to display the results
within the density range from $4\times10^{-5}$ to
$0.2$ fm$^{-3}$ in order to emphasize both the
neutron drip and the crust--core transitions.

The most striking feature of Fig.~\ref{eoss}
is the remarkable agreement between the outer crust
EOS predicted by the present model and that obtained
using CUTER v2 for all four QHD parametrizations.
Furthermore, the agreement between the two approaches
becomes increasingly pronounced as the baryon density
decreases. This result is particularly encouraging
given the remarkable simplicity of the present
formalism, which relies essentially on the properties
of infinite homogeneous nuclear matter and the
Bethe--Weizs\"acker mass formula. Despite its
simplified treatment and significantly reduced
computational complexity, the proposed approach is
capable of reproducing the outer crust EOS with
remarkable accuracy when compared with a considerably
more sophisticated theoretical framework.

Beyond the neutron drip threshold, however, the
differences between the two approaches become
significantly more pronounced. For the L3$\omega\rho$
and IU-FSU parametrizations, two distinct regimes can
be identified: the BW model predicts a softer EOS
throughout most of the inner crust, becoming stiffer
than that predicted by CUTER v2 in the vicinity of
the crust--core transition. A somewhat more complex
behavior is observed for the GM1 and NL3
parametrizations, for which three distinct regimes
emerge. In these cases, the EOS predicted by CUTER v2
is initially stiffer than that of the BW model
immediately after neutron drip, becomes softer at
intermediate densities, and becomes stiffer again
as the crust--core transition is approached. 
A particularly noteworthy feature is observed for
the GM1 parametrization, for which the pressure
predicted by CUTER v2 remains nearly constant over
an intermediate density range within the inner
crust, before exhibiting a steep increase towards
the crust--core transition.

Another interesting feature is that, at densities
around $5\times10^{-3}$ fm$^{-3}$, the EOS predicted
by the BW model already becomes remarkably close
to that of homogeneous matter. This behavior can be
readily understood since, at such densities, the EOS
is already dominated by the contribution of free
neutrons. Both the free neutron gas and homogeneous
matter in $\beta$ equilibrium are described directly
by the same underlying QHD parametrization. This is
not necessarily the case for CUTER v2, where the
interactions within the inner crust are described
through a finite-order expansion of the nuclear
metamodel rather than directly from QHD.
Similarly, the crust--core transition is noticeably
smoother within the BW framework, again reflecting
the dominant contribution of neutrons on both sides
of the transition, consistently described by the same
underlying QHD parametrization. In contrast, for
some parametrizations, particularly L3$\omega\rho$
and IU-FSU, the EOS obtained using CUTER v2 exhibits
a rapid increase in pressure near the crust--core
transition, even after applying the numerical matching
procedure based on the the power-law interpolation
given by Eq.~\eqref{powerlaw}.

\section{Neutron stars' macroscopic properties}
\label{sec:macroscopic_properties}

\begin{figure}[b]
\centering
\includegraphics[scale=.55, angle=270]{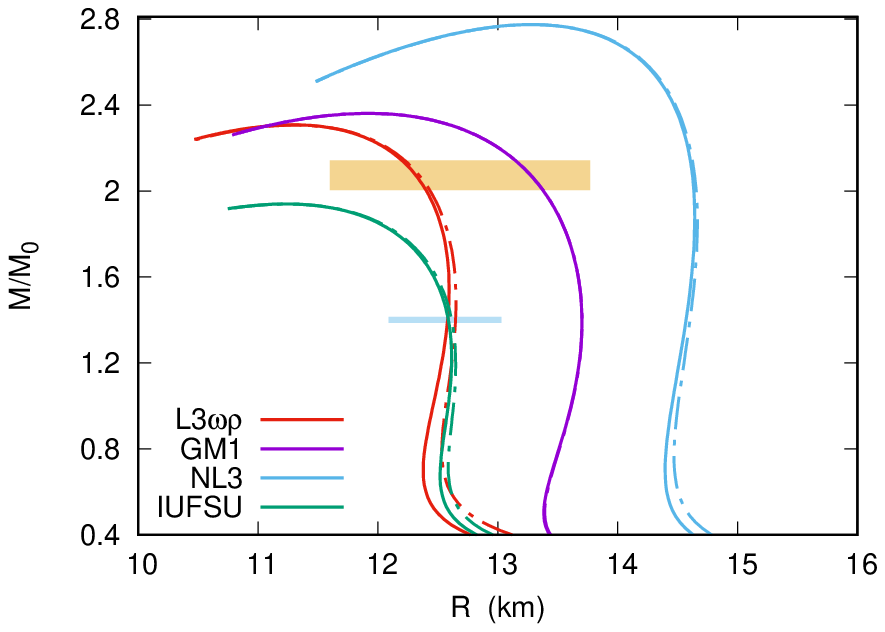}
\caption{Mass-radius relation for the four QHD models within the BW (solid lines) and the cuter (dashed lines) crust EOSs. The hatched areas represent the constraints related to the PSR J0740+6620 (yellowish) and the canonical 1.4$M_\odot$ (bluish), as discussed in the text~\cite{Salmi_2024,Miller_2026}.}
\label{tovs}
\end{figure}

I now employ the EOSs constructed in this work to
calculate some of the most relevant macroscopic
properties of neutron stars, namely the maximum mass
($M_{\rm max}$), as well as the radius ($R_{1.4}$),
dimensionless tidal deformability ($\Lambda_{1.4}$),
and moment of inertia ($I_{1.4}$) of a canonical
$1.4\,M_{\odot}$ neutron star.
The mass--radius relations obtained by solving the TOV
equations~\cite{TOV} are presented in Fig.~\ref{tovs},
alongside two modern observational constraints coming from the NICER X-ray telescope~\cite{NICER2012}. In Ref.~\cite{Salmi_2024}, the authors inferred the mass and radius of the PSR J0740+6620 with 3.6 years of NICER Data. They report $M = 2.073 \pm 0.069~M_\odot$, and $R = 12.49^{+1.28}_{-0.88}$ km. In the same sense, Ref.~\cite{Miller_2026} updated the constraint on the radius of the canonical 1.4 $M_\odot$ NS to lie in the range 12.56 $\pm$ 0.47 km, implying an uncertainty of only 4$\%$; both constraints are at the 68\% credible interval.

The next quantity analyzed is the dimensionless tidal
deformability parameter $\Lambda$, defined as:

\begin{equation}
\Lambda = \frac{2}{3}k_2 C^{-5},
\end{equation}
where $C = GM/R$ is the stellar compactness and $k_2$
is the tidal Love number. The tidal deformability quantifies the response of
a stellar body to the external tidal gravitational
field generated by a companion. The larger the value
of $\Lambda$, the more easily the star is deformed
under the action of tidal forces. Additional discussions on the dimensionless tidal
 parameter can be found in Refs.~\cite{tidal2010,Hinderer_2008,Chat2020,Flores2020} and the references therein. The analysis of the dimensionless tidal deformability
is particularly relevant since, as demonstrated in
Refs.~\cite{Pang2026PRD,LopesGrams2026}, it is highly sensitive to discontinuities
at the crust--core interface, which may lead to an
underestimation of $\Lambda$ by up to 20\%.

Finally, I analyze the stellar moment of inertia $I$,
calculated within the slow-rotation limit of the
Hartle--Thorne formalism, as defined in
Ref.~\cite{Glenbook}:

\begin{equation}
I = \frac{8\pi}{3}\int_0^R
r^4(\varepsilon+p)
\frac{e^{-\phi(r)}}{\sqrt{1-2Gm(r)/r}}
\frac{\bar{\omega}(r)}{\Omega}\,dr,
\end{equation}
where $\Omega$ is the angular velocity of the star,
$\bar{\omega}(r)=\Omega-\omega(r)$ accounts for the
relativistic frame-dragging effect, and $\phi(r)$ is
the gravitational metric function.

\begin{figure}[tb]
\centering
\includegraphics[scale=.55, angle=270]{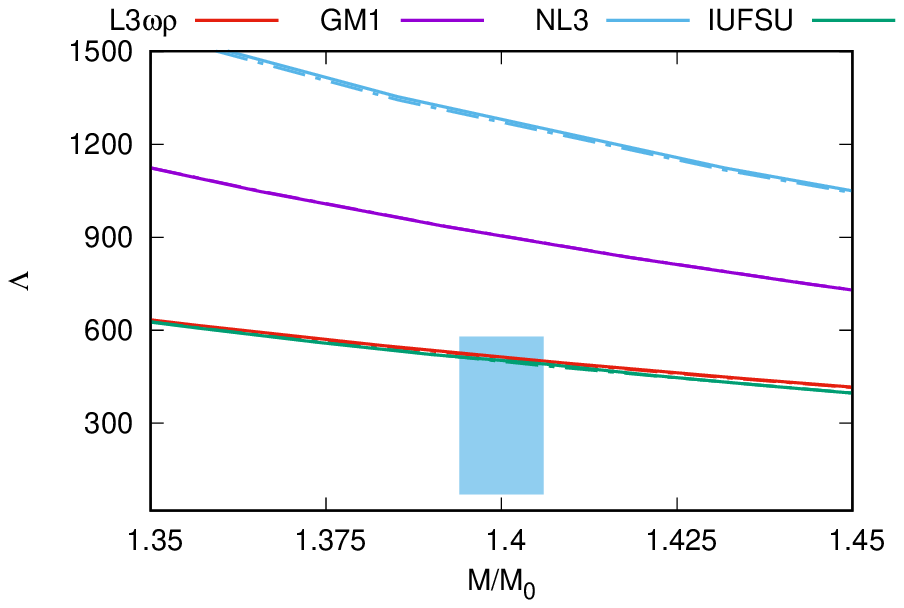} \\
\includegraphics[scale=.55, angle=270]{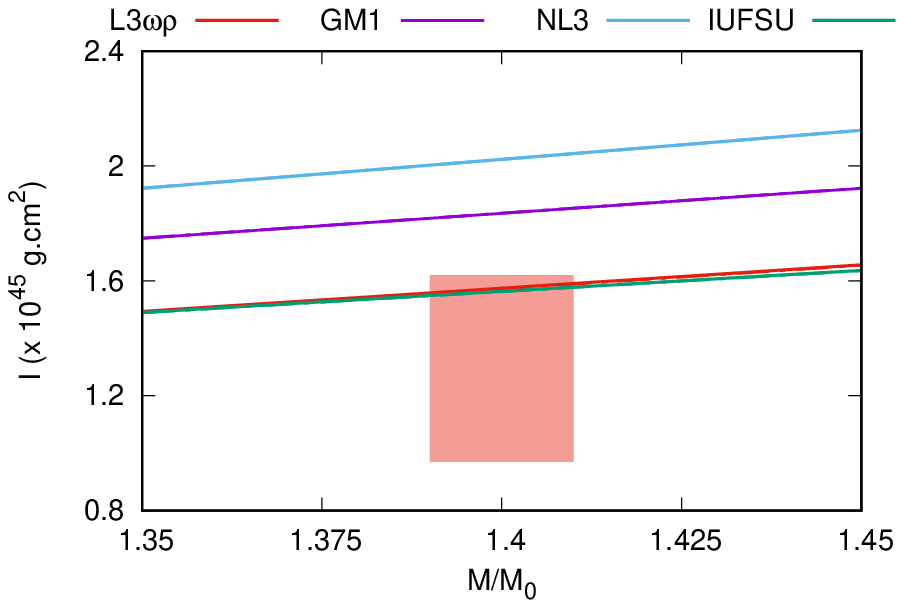}
\caption{Dimensionless tidal parameter $\Lambda$ (top) and
MOI (bottom) for the four QHD models within the BW (solid lines) and the cuter (dashed lines) crust EOSs. The hatched areas represent the inferred constraints, as discussed in the text~\cite{AbbottPRL,Wang2022PRC}.}
\label{TidMOI}
\end{figure}

Focusing on the canonical 1.4 $M_\odot$ stars,
the results for the dimensionless tidal deformability
and the moment of inertia (MOI) are presented in
Fig.~\ref{TidMOI}, together with the observational
constraint $70 < \Lambda_{1.4} < 580$ inferred from
the GW170817 event detected by the LIGO/Virgo
gravitational-wave observatories~\cite{AbbottPRL},
and the constraint
$I_{1.4}=1.22^{+0.40}_{-0.25}\times10^{45}$ g cm$^2$
inferred for the moment of inertia of a canonical
neutron star, as discussed in Ref.~\cite{Wang2022PRC}.
The results are summarized in Tab.~\ref{tab:NS_properties}.

\begin{table}[htb]
\centering
\caption{Macroscopic properties of neutron stars predicted
by the four QHD parametrizations using the BW and CUTER v2
crust descriptions. Radii are given in km and moments of
inertia in units of $10^{45}$ g cm$^2$.}
\label{tab:NS_properties}
\resizebox{\columnwidth}{!}{%
\begin{tabular}{llcccc}
\hline\hline
Model & Crust & $M_{\rm max}/M_\odot$
& $R_{1.4}$ & $\Lambda_{1.4}$ & $I_{1.4}$ \\
\hline
L3$\omega\rho$ & BW    & 2.308 & 12.59 & 512.6  & 1.574 \\
               & CUTER & 2.307 & 12.65 & 510.3  & 1.572 \\
\hline
GM1            & BW    & 2.361 & 13.71 & 903.4  & 1.835 \\
               & CUTER & 2.361 & 13.71 & 904.8  & 1.836 \\
\hline
NL3            & BW    & 2.775 & 14.58 & 1275.8 & 2.023 \\
               & CUTER & 2.775 & 14.61 & 1276.4 & 2.023 \\
\hline
IU-FSU         & BW    & 1.939 & 12.59 & 500.2  & 1.563 \\
               & CUTER & 1.939 & 12.62 & 499.4  & 1.563 \\
\hline\hline
\end{tabular}%
}
\end{table}

In Figs.~\ref{tovs} and~\ref{TidMOI}, solid lines
represent the stellar properties obtained using the
crust EOS constructed within the BW model, while
dashed lines correspond to those obtained using
CUTER v2. As can be seen, both approaches yield
remarkably similar results for all quantities
analyzed here. Indeed, the relative differences
between the predictions of the BW model and
CUTER v2 are $\lesssim 0.5\%$, with many of the
differences being considerably smaller. Therefore,
these differences do not warrant a detailed discussion.
Unsurprisingly, among the four parametrizations
considered here, only L3$\omega\rho$ satisfies all
the observational constraints presented in
Figs.~\ref{tovs} and~\ref{TidMOI}. This result was
expected, since this parametrization was specifically
developed to simultaneously satisfy constraints from
both terrestrial nuclear physics and astrophysical
observations~\cite{Lopes2022CTP,Lopes2024ApJ}.

\section{Final Remarks}
\label{sec:final_remarks}

In the present work, I developed a formalism connecting
two of the most traditional approaches in nuclear
physics, Walecka-type models of QHD and the
Bethe--Weizs\"acker mass formula~\cite{Bethe1936}. Starting from the
description of infinite homogeneous nuclear matter
within the mean-field approximation, I was able to
estimate all five coefficients of the nuclear mass
formula without introducing additional free parameters
into the underlying QHD model. A particularly remarkable
achievement of the present approach is that not a single
differential equation needs to be solved numerically
to describe finite nuclei. All calculations reduce to
algebraic equations and numerical quadratures, thus
preserving the mathematical simplicity, low computational
cost, and physical transparency of the mean-field
description of infinite homogeneous nuclear matter.

The only additional ansatz regarding the spatial
structure of nuclear matter introduced into the
present formalism is the functional form of the
baryon density profile $n(z)$. Two different
distributions were investigated, namely the Heaviside
and Woods--Saxon distributions. For all four QHD
parametrizations considered here, the Heaviside
distribution yields excessively large surface
coefficients, ranging from approximately 46 to 54 MeV,
whereas the Woods--Saxon distribution yields values
between 19 and 21 MeV, considerably closer to those
extracted from experimental nuclear data. These results
strongly suggest that, within the liquid-drop picture,
the formation of a sharp nuclear surface is energetically
disfavored. A finite surface diffuseness therefore
emerges as an energetic requirement for a realistic
description of finite nuclei within the proposed
formalism. Furthermore, since the diffuseness parameter
$d$ is determined variationally by minimizing the
surface energy, no additional free parameters are
introduced.

Adopting the Woods--Saxon density profile, I calculated
the binding energies per nucleon of eleven selected
nuclei for the four QHD parametrizations, considering
both the constant and mass-dependent prescriptions
for the asymmetry coefficient. Satisfactory results
were obtained in all cases, with mean absolute
percentage deviations below 2\% relative to the AME2020
data. Particularly remarkable are the results obtained
with the L3$\omega\rho$ parametrization, which was
originally developed exclusively to describe infinite
homogeneous nuclear matter and neutron star properties.
For this parametrization, I extended the analysis to
250 nuclei, spanning mass numbers from $A=16$ to
$A=265$, obtaining mean absolute percentage deviations
of only 0.62\% and 0.59\% for the constant and
mass-dependent asymmetry coefficients, respectively.
Such a remarkable level of agreement with the AME2020
data, considering the simplicity of the proposed
formalism, provides strong evidence of its robustness
in describing finite nuclei.

I subsequently extended the proposed formalism to
describe the crust of neutron stars, constructing
a unified EOS in which the same QHD parametrization
determines the coefficients of the nuclear mass
formula, the EOS of the free neutron gas in the
inner crust, and that of homogeneous nuclear matter
in the stellar core. The results were compared with
those obtained using CUTER v2, adopting a second-order
expansion of the nuclear metamodel. Despite the
considerably simpler treatment adopted here, a
remarkable agreement between the two approaches
was obtained throughout the outer crust for all
four parametrizations, with the agreement becoming
increasingly pronounced as the baryon density
decreases. Within the inner crust, more significant
differences emerge, with the present model
systematically predicting lower neutron drip and
crust--core transition densities. Nevertheless, the
direct description of the free neutron gas through
QHD favors a smoother connection between the
inhomogeneous crust and the homogeneous core.

Perhaps one of the most remarkable results of the
present work is that, despite the considerable
simplifications adopted in the description of the
neutron star crust, the predicted macroscopic stellar
properties are virtually indistinguishable from those
obtained using CUTER v2. Indeed, for all four QHD
parametrizations, the relative differences in the
maximum mass, canonical radius, dimensionless tidal
deformability, and moment of inertia remain below
approximately 0.5\%, with many of these differences
being considerably smaller. These results demonstrate
that the proposed formalism is sufficiently robust
to describe the macroscopic properties of neutron
stars, while preserving its mathematical simplicity
and low computational cost.

The limitations of the present formalism must also
be acknowledged. Owing to its simplified description
of nuclear structure, the model cannot directly
predict observables such as the neutron skin thickness,
nor explicitly describe nuclear shell effects and
deformations. Moreover, the adopted contact interaction
approximation for the pairing contribution fails to
reproduce the conventional $A^{-1/2}$ dependence.
The mass-dependent prescription for the asymmetry
coefficient $a_a(A)$ also deserves further investigation.
Although the adopted geometrical approach naturally
reproduces the $A^{-1/3}$ dependence and determines
the coefficient $b=3d/r_0$ without introducing additional
free parameters, the functional form proposed by
Danielewicz~\cite{Danielewicz2003} is not directly derived from QHD.
Obtaining such a functional dependence directly from
the underlying nuclear interaction represents another
possible improvement of the present formalism.

Regarding the inner crust, the assumption of
incompressible spherical nuclear droplets, the absence
of an explicit curvature term, and the lack of an
explicit treatment of the interaction between the
surrounding free neutron gas and the nuclear surface
constitute important simplifications, which may
partially account for the systematically lower values
of $n_{\rm drip}$ and $n_{\rm cc}$ predicted by the
present model compared with CUTER v2~\cite{Davis2024,Davis2025}.
Preliminary attempts to incorporate nuclear
compressibility through a quadratic expansion around
the saturation density brought the neutron drip
predictions closer to those obtained with CUTER v2.
Nevertheless, this modification excessively favored
the clustered phase at higher densities, ultimately
preventing the crust--core transition. Another
limitation arising from the incompressible liquid-drop
approximation is the tendency of some parametrizations
to minimize the energy per baryon by favoring smaller
values of $A$ in the inner crust. An additional
constraint preventing $A$ from decreasing with
increasing baryon density is therefore imposed to
avoid such configurations and reproduce the qualitative
behavior observed in CUTER v2. Regarding the curvature
term, its inclusion through conventional phenomenological
prescriptions would require several additional assumptions
and parameters that cannot be directly derived from QHD,
going against the central scope of the present work.
I therefore opted to retain the original incompressible
liquid-drop description without an explicit curvature
contribution. Finally, the restriction to spherical
clusters also prevents the description of nuclear
pasta phases within the current formalism.

Given the satisfactory results obtained for finite
nuclei and the outer crust of neutron stars, the next
step is to investigate in greater detail how the
description of the inner crust can be improved,
particularly by incorporating curvature effects,
nuclear compressibility, and the interaction between
the free neutron gas and the nuclear surface, while
preserving the simplicity of the underlying QHD
framework. Subsequent developments will focus on
extending the formalism to different nuclear geometries
to investigate nuclear pasta phases, as well as on
generalizing the present approach to account for
finite-temperature effects.

\vspace{0.75cm}

\section*{Declaration of generative AI}

During the preparation of this work, the author used
ChatGPT (OpenAI) to improve the grammar, clarity, and
readability of the manuscript; check and optimize Fortran
codes developed by the author himself; and assist in the
literature search. Additionally, Fig.~\ref{fig:WS} was
generated using ChatGPT based on the numerical values of
$Z$, $A$, $x$, $u$, and $R_{\rm WS}$ calculated and provided
by the author himself for each density. The author takes full
responsibility for the content of the present manuscript. \\

\textbf{Acknowledgments:} L.L.L.  was partially supported by CNPq (Brazil)
under Grant No. 305347/2024-1, and INCT-FNA Project 408419/2024-5.

\appendix

\section{Connection with the N\'emeth--Bethe formalism}
\label{app:NemethBethe}

The attentive reader may have already noticed that
the present work is strongly inspired by the seminal
paper of N\'emeth and Bethe~\cite{Nemeth1968}.
Indeed, one of the central ideas of the present work
is to revisit the physical concepts developed by
these authors almost six decades ago, replacing the
nuclear interaction based on the Reid potential with
modern QHD parametrizations.

To establish a more explicit connection between
the two formalisms, I begin with the definition of
the nuclear surface energy given by Eq.~(2.13) of
Ref.~\cite{Nemeth1968}:

\begin{equation}
\gamma A^{2/3}=W-AW_0
\end{equation}

\noindent
which can be expressed as:

\begin{equation}
\gamma A^{2/3}=
\int \left[
W(\rho)-W_0+
\frac{1}{2}E_F-\frac{1}{2}w(\rho)
\right]\rho\,d^3r.
\label{eq:NB_surface_energy}
\end{equation}

The physical meaning of this expression is that the
nuclear surface energy represents the excess energy
arising from the presence of an interface between
nuclear matter and the surrounding vacuum, relative
to a reference system of infinite homogeneous nuclear
matter at saturation containing the same number of
nucleons. The existence of this interface breaks
spatial translational invariance and modifies the
interaction environment of the nucleons near the
surface, owing to the absence of interacting nucleons
beyond the nuclear boundary. The resulting loss of
binding constitutes the energetic cost associated
with the formation of the nuclear surface.

In Eq.~(\ref{eq:NB_surface_energy}), $W(\rho)$ is the
energy per nucleon of infinite homogeneous nuclear
matter at density $\rho$, while $W_0=W(\rho_0)$ is
its value at the saturation density $\rho_0$.
The quantity $w(\rho)$ represents the chemical potential
of homogeneous nuclear matter at an arbitrary density
$\rho$, defined as:

\begin{equation}
w(\rho)=\frac{d}{d\rho}\left[\rho W(\rho)\right].
\label{eq:NB_fermi_energy}
\end{equation}

Note that the quantity $E_F$ also represents a
chemical potential, which, within the semi-infinite
nuclear matter approximation, corresponds to its value
at saturation, $E_F=w(\rho_0)=W_0$.

The difference between these two chemical potentials
is related to the modification of the long-range
nuclear interaction, as given by Eq.~(2.11) of
Ref.~\cite{Nemeth1968}:

\begin{equation}
E_F-w(\rho(\mathbf{r}))=
\int [\rho(\mathbf{r}')-\rho(\mathbf{r})]
V(\mathbf{r}-\mathbf{r}')\,d^3r',
\end{equation}
where $V(\mathbf{r}-\mathbf{r}')$ represents the
long-range nuclear interaction. This relation allows
Eq.~(\ref{eq:NB_surface_energy}) to be rewritten as:

\begin{align}
&\gamma A^{2/3}={}
\int \rho(\mathbf{r})
[W(\rho(\mathbf{r}))-W_0]\,d^3r
\nonumber\\
&+\frac{1}{2}\iint
\rho(\mathbf{r})
[\rho(\mathbf{r}')-\rho(\mathbf{r})]
\times V(\mathbf{r}-\mathbf{r}')
\,d^3r'\,d^3r.
\label{eq:NB_surface_explicit}
\end{align}

The connection between the two formalisms can now
be established by identifying the quantities appearing
in Eq.~(\ref{eq:NB_surface_explicit}) with those
employed in the present QHD framework:

\begin{align}
& \rho(\mathbf{r}) \longrightarrow n(z), \quad 
W(\rho) \longrightarrow \frac{\varepsilon(n)}{n}-M, \nonumber \\
& W_0 \longrightarrow \frac{\varepsilon(n_0)}{n_0}-M,\quad
\gamma \longrightarrow a_S.
\end{align}

Consequently, the first integrand in
Eq.~(\ref{eq:NB_surface_explicit}) becomes:

\begin{equation}
\rho[W(\rho)-W_0]
\longrightarrow
\varepsilon(n(z))-
\frac{\varepsilon(n_0)}{n_0}n(z).
\end{equation}

Regarding the nuclear interaction
$V(\mathbf{r}-\mathbf{r}')$, the Reid-based interaction
employed by N\'emeth and Bethe is replaced, within
the bare meson-exchange approximation, by the Yukawa
potentials associated with the $\sigma$ and $\omega$
mesons, given in Eq.~(\ref{eq:Yukawa_potential}).

Taking into account that the scalar meson couples
to the scalar density $n_s$, while the vector meson
couples to the baryon density $n$, the corresponding
correction to the interaction energy density is
given by:

\begin{align}
\Delta\varepsilon_{\rm int}(z)={}&
\frac{n_s(z)}{2}\int d^3r'\,
[n_s(z')-n_s(z)]V_\sigma(r)
\nonumber\\
&+\frac{n(z)}{2}\int d^3r'\,
[n(z')-n(z)]V_\omega(r),
\label{eq:interaction_correction}
\end{align}
where $V_\sigma(r)$ and $V_\omega(r)$ are the
attractive scalar and repulsive vector contributions
to the Yukawa potential, respectively, and
$r=|\mathbf{r}-\mathbf{r}'|$.

For the Heaviside density profile, the local
contribution to the surface energy vanishes
identically, since the baryon density is either
$n_0$ or zero. Substituting $n(z)=n_0\Theta(-z)$
and $n_s(z)=n_{s,0}\Theta(-z)$ into
Eq.~(\ref{eq:interaction_correction}) and integrating
over the spatial coordinate $z$, one directly
recovers Eq.~(\ref{eq:tau_heaviside}). 
For the Woods--Saxon density profile, on the other
hand, both contributions are present. Adopting the
mesonic gradient approximation for the correction
to the interaction energy density and minimizing
the surface tension with respect to the diffuseness
parameter $d$, one obtains
Eq.~(\ref{eq:tau_WS_final}).

Since these calculations are performed within the
semi-infinite nuclear matter approximation, the
geometrical factor $4\pi r_0^2$ is required to connect
the surface tension $\tau$ to the surface coefficient
$a_S$ of a spherical nucleus, as established in
Eq.~(\ref{eq:surface_coefficient}), following the
standard prescription adopted in
Refs.~\cite{Nemeth1968,Centelles1998,DelEstal1999}.

In addition to the surface energy, the same
prescription of Ref.~\cite{Nemeth1968} can be employed
to determine the nuclear surface thickness, $b$,
which is defined in terms of the maximum absolute
value of the density gradient:

\begin{equation}
b=\frac{n_0}{
\displaystyle\max_z\left|\frac{dn}{dz}\right|}.
\label{eq:surface_thickness}
\end{equation}

For the Woods--Saxon density profile, the maximum
absolute value of the density gradient occurs at
$z=0$, where:

\begin{equation}
\left|\frac{dn}{dz}\right|_{\rm max}
=\frac{n_0}{4d}.
\end{equation}

Consequently, the nuclear surface thickness is
simply given by $b=4d$.
Using the values of $d$ presented in
Tab.~\ref{tab:BW_coefficients}, one obtains surface
thicknesses of 1.82, 1.70, 1.88, and 1.99 fm for
the L3$\omega\rho$, GM1, NL3, and IU-FSU
parametrizations, respectively. All four
parametrizations predict surface thicknesses
of comparable magnitude to the one presented in Ref.~\cite{Nemeth1968}, 2.2 fm.

Alternatively, following the more recent prescription
adopted in Refs.~\cite{Centelles1998,DelEstal1999},
the surface thickness $t$ is defined as the distance
over which the baryon density decreases from 90\% to
10\% of its saturation value. For the Woods--Saxon
distribution, this yields $t=4d\ln(3)$. The corresponding
values are 2.00, 1.87, 2.07, and 2.19 fm for the
L3$\omega\rho$, GM1, NL3, and IU-FSU parametrizations,
respectively. Considering the simplicity of the present
model, these predictions are reasonably close to the
empirical values of 2.2--2.5 fm reported in
Ref.~\cite{DelEstal1999}.

\section{Public availability of the executable}
\label{app:code}

I decided to make publicly available the executable
of the Fortran program I developed, employed in this manuscript
to calculate the Bethe--Weizs\"acker mass formula
coefficients and construct the neutron star crust EOS.
The program requires only the parameters of the
underlying QHD model, supplied through the input
file \texttt{QHD.dat}. The source code is not currently
available, as it is still under development. However,
I intend to make it publicly available sometime in
the future.

Several works have investigated the issues associated
with the use of non-unified EOSs, notably
Refs.~\cite{Fortin2016,Pang2026PRD,LopesGrams2026}.
In particular, Ref.~\cite{Fortin2016} shows that adopting
the BPS+BBP EOSs~\cite{BPS,BBP} up to a baryon density
of 0.01 fm$^{-3}$ and simply gluing them to the core EOS
can lead to variations of approximately 150 m
(less than 1.5\%) in the radius of canonical neutron stars.
A considerably more severe issue arises in the
calculation of the dimensionless tidal deformability
$\Lambda$. As shown in
Refs.~\cite{Pang2026PRD,LopesGrams2026}, if the
discontinuity at the crust--core interface is not
properly treated, it can lead to an underestimation
of $\Lambda$ by approximately 20\%.

At least for the parametrizations investigated in
this work, the publicly available executable
significantly mitigates these issues, reducing the
uncertainties associated with the stellar radius and,
more importantly, the tidal deformability. Therefore,
it represents a useful alternative for researchers
who do not have access to a more sophisticated
unified EOS.

The executable searches for the crust--core transition
based on the energetically favored phase, as described
in the main text. However, if the energetic criterion
is not satisfied, a secondary criterion is employed,
based on the geometrical limit of validity of the
spherical nuclear cluster approximation
$u \to {\sqrt{3}\pi}/{8}\simeq 0.6802.$
This condition corresponds to neighboring nuclear
clusters coming into contact in a bcc lattice and
was originally employed by Baym, Bethe, and
Pethick~\cite{BBP} to establish the geometrical
limit of the spherical nuclear description.

In addition to the four QHD parametrizations
investigated in this work, the executable was also
tested for the FSU2R~\cite{Tolos2017} and BigApple~\cite{BigApple}
parametrizations (with modified masses for the $\sigma$ meson, as done in
the other parametrizations, to improve the agreement with the
experimental binding energies of the eleven benchmark
nuclei listed in Table~\ref{tab:binding_energy}).
Among the six models considered, only BigApple
requires the geometrical criterion to determine the
crust--core transition. Although the homogeneous
phase does not become energetically favored before
the geometrical limit is reached, the numerical
matching procedure based on polynomial interpolation
still ensures a smooth and mechanically stable EOS 
and all the predicted macroscopic stellar properties
remain within $\lesssim 0.5\%$ of the results obtained
using CUTER v2. 
Howbeit, since the executable has been tested only
for these six QHD parametrizations, no conclusions
can be drawn regarding its applicability to other
parametrizations.

The executable, together with the README file and a sample
QHD parametrization, is freely available for download from
my personal website (see Ref.~\cite{LopesPersonal}), under
the entry dated 29/12/2026. 
The files shall remain publicly available for as long
as Google continues to host my personal website free
of charge.

\bibliography{aref}

\end{document}